\documentclass[letterpaper]{article}

\usepackage[T1]{fontenc}

\usepackage{geometry}
\usepackage{setspace}
\usepackage{booktabs}
\usepackage{rotating}
\usepackage[articletitle=true]{achemso}
\usepackage{url}

\usepackage{graphicx}
\usepackage{float}
\newfloat{scheme}{htbp}{los}
\floatname{scheme}{Scheme}
\floatname{chart}{Chart}
\newfloat{graph}{htbp}{loh}

\usepackage{chemformula} 
\usepackage[version = 4]{mhchem} 

\usepackage{authblk}
\author[1]{Sri Maddukuri}
\author[2]{Pinar Akcora}
\author[1,3]{Sinan Keten*}
\affil[1]{Department of Mechanical Engineering, Northwestern University, Evanston, Illinois 60208, United States}
\affil[2]{Department of Chemical Engineering and Materials Science, Stevens Institute of Technology, Hoboken, New Jersey 07030, United States}
\affil[3]{Department of Civil and Environmental Engineering, Northwestern University, Evanston, Illinois, 60208, United States}

\title{Loop-linear graft blend improves the mechanical properties of polymer nanocomposites}
\date{*Email: s-keten@northwestern.edu}

\begin{document}

\maketitle

\begin{center}
{\footnotesize Preprint. This is the un-refereed author version of a manuscript currently under review at \textit{ACS Macro Letters}.}
\end{center}

\begin{abstract}

Grafted nanoparticles (gNPs) mechanically reinforce the polymer matrix through graft--matrix entanglements along with inter-particle graft--graft entanglements, which depend on graft length, grafting density, and nanoparticle (NP) loading. Here we show, by chemistry-specific coarse-grained molecular dynamics of poly(methyl methacrylate)-grafted silica, that the loop graft fraction \(\lambda_{\text{loop}}\), the ratio of loops to total grafts on each particle, drives toughness through the type of load-bearing entanglements rather than the total number. At equal grafted mass, toughness peaks at \(\lambda_{\text{loop}} = 0.33\) in matrix-free gNP assemblies and falls at 0 and 1. This is because the share of inter-particle threading of non-concatenated loops and linear grafts in the network drives toughness. In composites, the matrix screens inter-particle threading with alternative load-bearing graft--matrix entanglements, and the blended corona still carries a larger share of these bridging entanglements and shows the highest relative viscosity relative to the matrix. This advantage grows with NP content, as interparticle threading and entanglements become prevalent, but weakens from sparse to dense grafting, where added entanglements form inside a particle's corona. These findings affirm graft topology as a route to engineering a mechanically effective interfacial entanglement network in polymer nanocomposites. 
 
\end{abstract}

\section*{Keywords}
coarse-grained molecular dynamics, polymer nanocomposites, loop-grafted nanoparticles, polymer topology, entanglements, mechanical properties.\\


Polymer nanocomposites reach combinations of stiffness, toughness, and strength that neither the polymer nor the filler attains alone, which has enabled applications in electronics, membranes, shape-memory, and self-healing materials.\cite{29,49,54} Realizing strong mechanical reinforcement requires control over nanoparticle (NP) dispersion, typically through grafting chains covalently to the particle surfaces.\cite{38,36,78} In the resulting grafted-nanoparticle composites (gNPCs) and their matrix-free assemblies (gNPs), the mechanical reinforcement comes from entanglements that bridge neighboring particles.  gNP assemblies in particular pack into highly interpenetrated coronas and allow mechanical properties to be tuned at higher particle loading fractions than non-grafted composites.\cite{3,4,5,12,20,21,39,46,47,48,73} This motivated extensive exploration of how mechanical properties depend on molecular design parameters such as NP size and loading, chemistry, graft length, and grafting density.\cite{15,27,28,30,31,32,40,41}

These design variables largely set how much polymer sits between neighboring particles in the semi-dilute polymer brush regime and interstitial sites. Instead, a second group of strategies focuses on engineering the polymer architecture. The star architecture and bidispersity toughen glassy films,\cite{43,44,45} and binary assemblies of two grafted particles that differ in core size, molecular weight, and grafting density raise modulus and toughness together through more effective interparticle entanglements.\cite{76} The topology of the graft belongs to this group but has remained largely unexplored because the closure of a linear graft into a loop on a spherical particle was not synthetically feasible until recently.\cite{59}

Loop grafts were originally motivated by the goal of designing dynamically heterogeneous interfaces around particles.\cite{28,69,80,82,83,84} When combined with a chemically distinct low glass transition temperature matrix polymer, loop grafts are expected to create dynamic heterogeneities in which linear matrix chains thread through the loops, enabling reinforcement and a temperature-dependent enhancement of the modulus. This threading mechanism presents an intriguing opportunity to engineer the toughness by controlling the fraction of linear and loop grafts on individual NPs. Such a strategy has direct practical implications for thin-film applications, because fully non-concatenated loop grafts cannot interlock and fail to form uniform films. Linear grafts, on the other hand, supply the entanglements needed for film formation.

Studies on ring--linear polymer blends support this assumption, where threading has been shown to govern ring conformation, miscibility, relaxation\cite {9,10,11,17,23,24,25,26,64,65,67} and mechanical performance.\cite{16,18,19} For example, kinks between linear and ring chains set the maximum tensile stress of cross-linked linear-ring networks,\cite{16} and diblock rings threaded from both sides by linear chains act as topological adhesives at an immiscible polymer interface.\cite{77} 

These insights have not yet been carried over extensively to grafted particles, where curvature, finite grafting density, and radially varying brush concentration create a different interfacial environment. Recently synthesized loop-grafted particle assemblies and gNPCs exhibit altered interfacial dynamics and increased glass transition temperature. But determining the fraction of loops on each NP remains challenging with spectroscopic techniques, particularly for the long chains.\cite{59} Simulations of soft particles, grafted exclusively with rings, in the matrix have shown improved mechanical performance under uniaxial tensile loading by tuning graft--matrix interaction strengths.\cite{74} Here, we treat the proportion of loops on rigid spherical NPs as a controlled design variable and uncover a non-monotonic dependence of toughness on the graft topology under uniaxial tensile deformation. Interestingly, blending loops and linear grafts toughens matrix-free gNP assemblies beyond pure architecture at fixed grafted mass, as threading provides an additional mechanism for mechanical reinforcement across particle interfaces. This study ascertains that not just the number of entanglements but also the type of interparticle connectivity is significant for mechanical properties. 
Our recent complementary work addresses conformational swelling of loops in the presence of linear grafts on the same particle and their interfacial interactions.\cite{maddukuri2026} This letter focuses on mechanics alone.\\




We performed molecular dynamics simulations in LAMMPS\cite{1} using the chemistry-specific two-bead coarse-grained model of poly(methyl methacrylate) (PMMA), which has a methacrylate backbone bead and a methyl side bead.\cite{2} The model reproduces the density, chain statistics, and glass transition of PMMA. The nanoparticle is a rigid hollow sphere of radius 2~nm assembled from silica beads. Molecular weights of the grafts and matrix are tabulated in Table~S1. The Lennard-Jones (LJ) force field, equilibration, and uniaxial tensile loading protocols are detailed in the Supporting Information.\cite{73} The systems are pulled in the \(x\) direction at a strain rate of \(2.5 \times 10^8~\text{s}^{-1}\).

\begin{table}
  \caption{Design space of the twelve gNPs and gNPCs. Sites or strands per NP \(=\) linear grafts \(+\ 2\times\)loop grafts, and chains per NP \(=\) linear grafts \(+\) loop grafts. Fixing the strand density fixes the grafted mass per particle, while \(\lambda_{\text{loop}}\) redistributes it between the two topologies. We increased nanoparticle content in gNPCs by removing the matrix until we reached matrix-free gNP assemblies. Full compositions are given in Table~S1.\\}
  \label{tbl:design}
  \small
  \centering
  \begin{tabular}{lccccccc}
    \toprule
    & & & \multicolumn{2}{c}{Grafts per NP} & & \multicolumn{2}{c}{NP content (wt\%)} \\
    \cmidrule(lr){4-5} \cmidrule(lr){7-8}
    Architecture & \(\lambda_{\text{loop}}\) & \shortstack{Total\\sites} & Linear & Loop &
    \shortstack{Chains\\ $/$nm\(^{2}\)} & gNPC & gNP \\
    \midrule
    \multicolumn{8}{l}{\textit{0.40 strands/nm\(^2\), 1000 graft beads per NP}} \\
    Linear      & 0     & 20 & 20 & 0  & 0.40 & 10.3, 15.2 & 28.7 \\
    Loop/Linear & 0.33  & 20 & 10 & 5  & 0.30 & 10.3, 15.2 & 28.7 \\
    Loop        & 1     & 20 & 0  & 10 & 0.20 & 10.3       & 28.7 \\
    \midrule
    \multicolumn{8}{l}{\textit{0.64 strands/nm\(^2\), 1600 graft beads per NP}} \\
    Linear      & 0     & 32 & 32 & 0 & 0.64 & 9.0 & 20.1 \\
    Loop/Linear & 0.33  & 32 & 16 & 8 & 0.48 & 9.0 & 20.1 \\
    \bottomrule
  \end{tabular}
\end{table}

A loop graft occupies two grafting sites and carries no free chain ends, whereas a linear graft occupies one site and carries one free end. Fixing the number of grafted strands per unit area therefore fixes the grafted mass per particle at 1000 and 1600 monomers for 0.40 and 0.64 strands/nm\(^2\), respectively. Within that constraint, the loop graft fraction \(\lambda_{\text{loop}}\), the fraction of grafted chains that are loops, exchanges chain ends for topological constraint without altering how much polymer is present. At 0.40 strands/nm\(^2\), increasing \(\lambda_{\text{loop}}\) from 0 to 0.33 to 1 reduces chain density from 0.40 to 0.30 to 0.20 chains/nm\(^2\) and free ends per particle from 20 to 10 to 0 (Table~\ref{tbl:design}). The three architectures are named Linear- (\(\lambda_{\text{loop}} = 0\)), Loop/Linear- (\(\lambda_{\text{loop}} = 0.33\)) and Loop- (\(\lambda_{\text{loop}} = 1\)). Strand rather than chain density is the appropriate invariant to study first, since brushes compared at a fixed number of chains per unit area differ in grafted mass and would report these crowding differences rather than in topology alone.\cite{75} The twelve systems span both gNPs and gNPCs, two strand densities, and NP loading varied by diluting the matrix chains in the system, and are detailed in Table~S1. Each was run as three independent trials, with uncertainties reported as one standard deviation and comparisons made using two-sided Welch's \(t\)-tests.\\

\vspace{5pt}

\begin{figure}[!h]
    \centering
    \includegraphics[width=400pt]{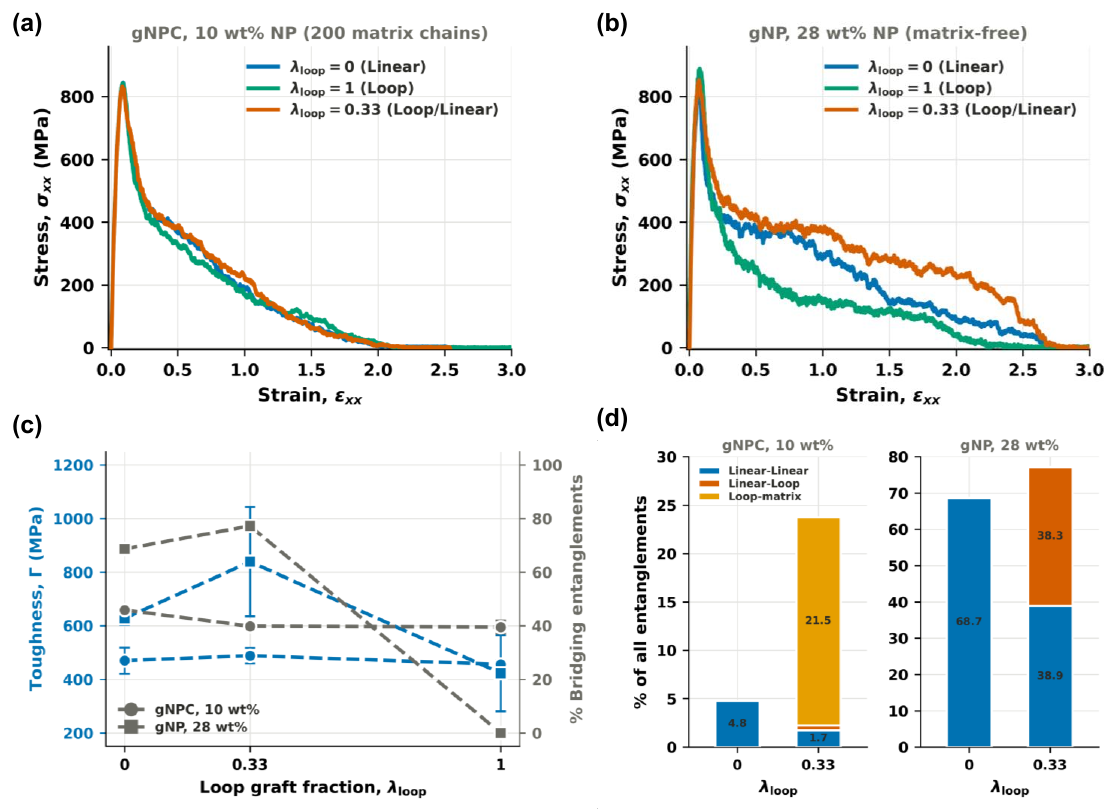}
    \caption{Uniaxial tensile stress--strain response at 0.40 strands/nm\(^2\) for all three architectures, \(\lambda_{\text{loop}} = 0\), 0.33, and 1, in (a) gNPCs at 10 NP wt\% and (b) gNPs at 28 NP wt\%. (c) Toughness \(\Gamma\) against \(\lambda_{\text{loop}}\) for both systems, with the bridging-entanglement (inter-gNP $+$ graft-matrix) share of the total entanglement on the right axis as grey symbols. (d) Percentage share of linear--loop threading and linear--linear inter-gNP entanglements and loop--matrix entanglements relative to total entanglements for both systems. Error bars are one standard deviation over three independent trials.}
    \label{Fig2}
\end{figure}

Three graft architectures, \(\lambda_{\text{loop}}\), were compared at a fixed grafted mass per particle. The uniaxial tensile stress-strain response \((\sigma_{xx}-\varepsilon_{xx})\) of gNPCs and gNPs are shown in Figure~\ref{Fig2}a,b, respectively. All six systems exhibit post-yield softening and failure through crazing, void growth and coalescence, and chain disentanglement. The absence of strain hardening is attributed to short chain length. With \(N / N_e < 4\), where \(N\) is the polymer chain length and \(N_e\) is the entanglement length, failure is dominated by chain pullout rather than chain scission.\cite{5,39,46,47,48} Differences in interfacial interactions and local graft packing \cite{47} contribute to the higher modulus of gNPs (\(\sim 20~\text{GPa}\)) than gNPCs (\(\sim 17~\text{GPa}\)).

Despite the architectural differences between linear and loop grafts and their threading behavior, gNPCs exhibit only marginal differences in modulus, peak stress, and toughness (Figure~\ref{Fig2}a and Figure~S1). This weak architectural dependence arises from relatively weak interphases at low grafting density and molecular weights.\cite{48,49} Removing the matrix, however, reveals a pronounced dependence of mechanical properties on graft topology (Figure~\ref{Fig2}b).

The peak stress \(\sigma_{\max}\) of gNPs rises monotonically with \(\lambda_{\text{loop}}\) by 10\% (two-sided Welch's \(t\)-test, \(p = 0.005\)), whereas toughness \(\Gamma\) reaches a maximum at \(\lambda_{\text{loop}} = 0.33\) (Figure~S1 and Figure~\ref{Fig2}c). While peak stress reflects local polymer packing, sustained flow stress, ductility, and energy absorption require an interconnected load-bearing entanglement network. The Z1+ analysis\cite{13} detects no entanglements in Loop-gNP, consistent with the topological constraints of non-concatenated rings.\cite{23,53} Consequently, Loop-gNP exhibits lower flow stress, failure strain, and toughness despite its higher yield strength. In contrast, matrix chains provide threading partners in Loop-gNPC, resulting in comparable ductility, flow stress, and toughness to the other gNPCs (Figure~S1).

Remarkably, Loop/Linear-gNP exhibits greater toughness than Linear-gNP despite having roughly half as many inter-gNP entanglements per chain (Figure S1f and Figure~\ref{Fig2}c,d). At \(\lambda_{\text{loop}} = 0.33\), the threading between a loop on one NP and a linear graft on another accounts for more than a third of the entire entanglement network. These Velcro-like inter-particle threadings \cite{10,17} introduce topological constraints that can act as slip links at short timescales and improve the material's toughness.\cite{72} Their potential for mechanical reinforcement is consistent with observations in crosslinked linear--ring blends \cite{16} and ring-grafted fillers.\cite{74}

Toughness follows the share of the network that can bridge two particles, either through direct inter-gNP entanglements or graft-matrix entanglements (Figure~\ref{Fig2}c and the stress contour maps in the Supporting Information). Therefore, the bridging entanglements (inter-gNP $+$ graft-matrix) count reflects the capacity to form such load-bearing pathways rather than the actual number of pathways. Although raw inter-gNP count falls monotonically with \(\lambda_{\text{loop}}\) in both gNPs and gNPCs (Figures~S1e,f), introducing loops creates interparticle threading that enhances the mechanical effectiveness of the entanglement network. This interpretation is consistent with the role of inter-gNP entanglements in forming the load-bearing cross-fibrils.\cite{5,39} These findings reveal that graft topology offers a route to enhancing toughness through the nature and distribution of entanglements rather than simply increasing their number.\\



\begin{figure}[!h]
    \centering
    \includegraphics[width=400pt]{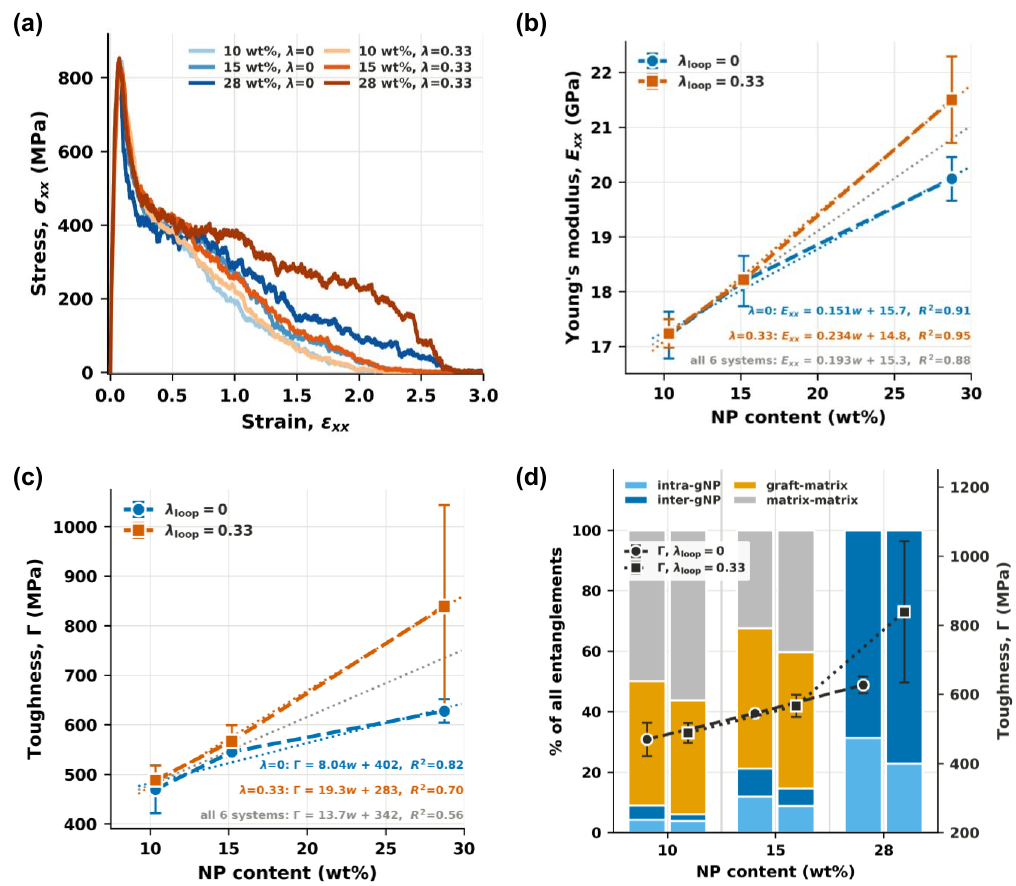}
    \caption{(a) Stress--strain response at 10, 15 and 28 NP wt\% for \(\lambda_{\text{loop}} = 0\) and 0.33. (b) Modulus \(E\) and (c) toughness \(\Gamma\) against nanoparticle content, each with a linear fit and coefficients of determination per \(\lambda_{\text{loop}}\) and a fit across all systems. (d) Entanglement shares of each type relative to total entanglement versus nanoparticle content, with toughness overlaid on the right axis as dark blue symbols.}
    \label{Fig3}
\end{figure}

To investigate how NP content regulates the mechanical advantage of mixed graft topology, we increased NP content from 10 to 15 wt\% by removing half the matrix and then to 28 wt\% gNPs for both \(\lambda_{\text{loop}}=0\) and 0.33. The failure mechanism remains unchanged across NP loadings (Figure~\ref{Fig3}a). The modulus rises monotonically with nanoparticle content in both architectures, with negligible architectural differences at 10 and 15 NP wt\% (Figure~\ref{Fig3}b). A single fit against \(\phi_{\text{NP}}\) across the six systems gives \(R^2 = 0.88\), establishing filler content as the dominant contributor to stiffness, and architecture only enters in matrix-free gNP assemblies at 28 wt\%.  

Unlike stiffness, toughness exhibits a stronger dependence on graft topology as NP content increases (Figure~\ref{Fig3}c). Both gNPs are tougher than their gNPC counterparts, with the largest architectural difference emerging at 28 NP wt\%, where Loop/Linear-gNP sustains higher post-yield stresses than Linear-gNP (Figure~\ref{Fig3}a). Interestingly, the toughness gained by Linear-gNP upon matrix removal arises primarily from an 18\% increase in failure strain (Figure~S3). Thus, matrix removal enhances toughness through greater extensibility in Linear-gNP and the additional benefit of sustained post-yield stress in Loop/Linear-gNP.

The architectural advantage coincides with a redistribution of the entanglement network from graft–matrix to inter-gNP entanglements (Figure~\ref{Fig3}d). The combined share of these bridging entanglements correlates more closely with toughness than the absolute entanglement counts per chain (Figure~S3d). Upon matrix removal, the inter-gNP entanglement share increases approximately from 5\% to 70\%. Interestingly, inter-gNP linear–loop threading accounts for 0.5\%, 3.5\%, and 38\% of the total entanglements at 10, 15, and 28 NP wt\%, respectively. Thus, reduced interparticle spacing with matrix removal (Figure~S4) promotes interpenetration between neighboring graft coronas, which is known to govern the mechanical response of gNPs. \cite{5,73} Our results reveal that the mechanical advantage of introducing loops depends on the interfacial region, with substantial reinforcement emerging when direct interparticle threading becomes prevalent.\\



\begin{figure}[!h]
    \centering
    \includegraphics[width=400pt]{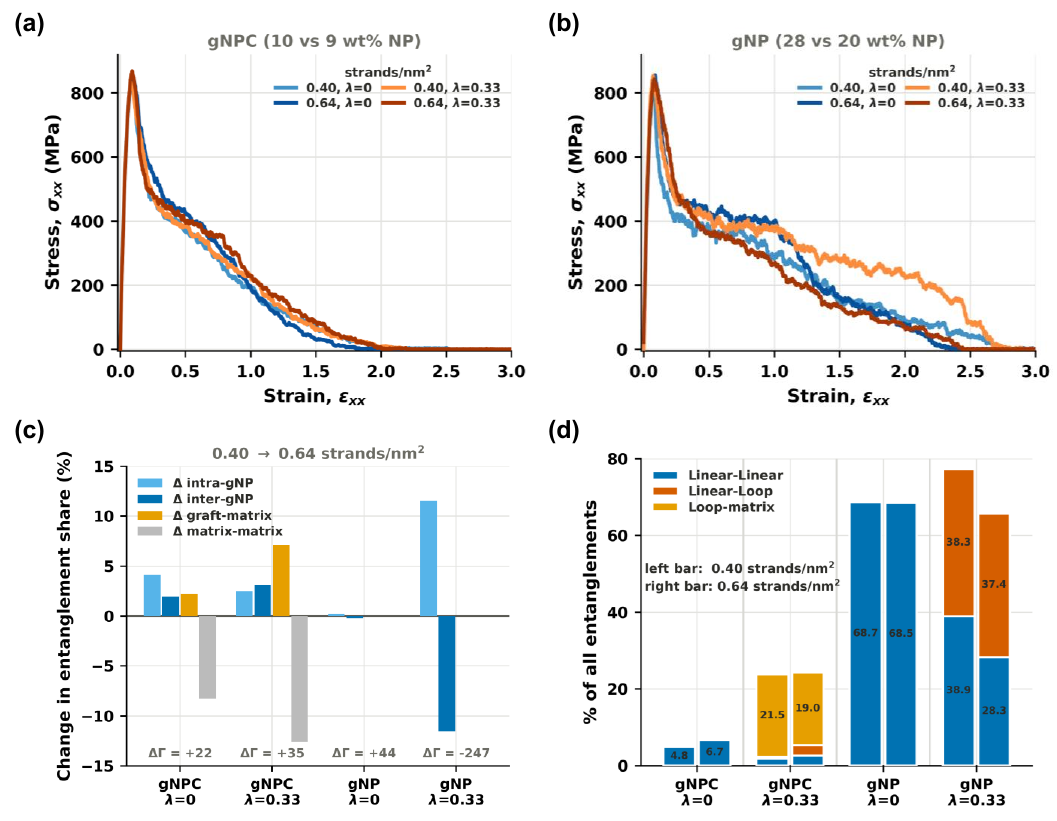}
    \caption{Stress--strain response at 0.40 and 0.64 strands/nm\(^2\) for (a) gNPCs, at 10 and 9 NP wt\%, and (b) gNPs at 28 and 20 NP wt\%. (c) Change in percentage share of each entanglement type relative to total entanglement upon increasing strand density from 0.40 to 0.64 strands/nm\(^2\), with the corresponding change in toughness annotated beneath each pair. (d) Percentage shares of linear--linear and linear--loop inter-gNP entanglements and loop--matrix entanglements relative to total entanglements. The left bar of each pair is at 0.40 strands/nm\(^2\) and the right bar at 0.64.}
    \label{Fig4}
\end{figure}

Raising the strand density from 0.40 to 0.64 strands/nm\(^2\) increases the grafted mass per particle by 60\%, consequently reducing the NP content in gNPs and gNPCs (Table~\ref{tbl:design}). The stress--strain responses of gNPCs and gNPs are shown in Figure~\ref{Fig4}a,b, respectively. Remarkably, the increase in grafted mass diminishes the toughness advantage of Loop/Linear-gNP, as the post-yield stress falls (Figure~\ref{Fig4}b). Although both gNPs lose extensibility (Figure~S5b), toughness increases modestly in Linear-gNP because of the increased flow stress from 367 to 420~MPa (\(p = 0.001\)) (Figure~S5e). 

The entanglement partition accounts for this (Figure~\ref{Fig4}c,d). In Loop/Linear-gNP, the inter-gNP share falls from 77.2 to 65.7\% with a corresponding increase in the intra-gNP share from 22.8 to 34.3\% (\(p = 0.0012\)). Increasing strand density increases interparticle spacing without appreciably changing the effective graft size (Figure~S6), potentially limiting interdigitation between neighboring coronas.\cite{5,49} Unlike linear grafts, loops are constrained at both ends, which favors threading with neighboring linear grafts within their own corona as grafting density increases. The resulting redistribution toward intra-gNP entanglements in Loop/Linear-gNP limits the fraction of entanglements that directly bridge neighboring particles and contribute towards load transfer, unlike in Linear-gNP. This architectural dependence suggests that increasing strand density influences the preferential entanglement partners of grafts, rather than substantially altering their effective conformational dimensions.

In contrast, increasing strand density in gNPCs raises both inter-gNP and the graft--matrix share at the expense of matrix-matrix entanglements (Figure~\ref{Fig4}c). The increase in graft--matrix, inter-gNP entanglements, as well as loop--linear threading, is more pronounced in Loop/Linear-gNPC than in Linear-gNPC. This enhanced connectivity accompanies the larger toughness gain in Loop/Linear-gNPC.

Even when the number of linear grafts in Loop/Linear-gNP approaches that in Linear-gNP (16 versus 20), the higher chain-density Loop/Linear-gNP exhibits lower toughness, 591 versus 627 MPa (Figure~S7), despite carrying 60\% more grafted mass. Interestingly, the corresponding Loop/Linear-gNPC retains its toughness advantage (523 versus 470 MPa). These findings reveal that increasing grafting density does not necessarily amplify topological reinforcement. Instead, the advantage of loop grafts depends on whether the surrounding interphase favors threadings that connect neighboring particles.\\



Although the toughness advantage of mixed graft topology is less pronounced in gNPCs, introducing loops can alter graft conformations through entangling and threading with matrix chains. To explore the implications of these conformational changes for the hydrodynamic response of gNPCs, we estimate the relative viscosity, \(\eta_r\), ratio of the viscosity of gNPCs to the homopolymer matrix, using the modified Einstein relation, eqn~\ref{eqn:visco}.\cite{27,28,69}

\begin{equation}
  \eta_r = \frac{\eta_{\text{gNPC}}}{\eta_{\text{matrix}}}
    = 1 + 2.5\,\phi_{\text{NP}} \left( 1 + \frac{4 R_{g,\text{eff}}}{D} \right)^3
  \label{eqn:visco}
\end{equation}

\begin{figure}
    \centering
    \includegraphics[width=470pt]{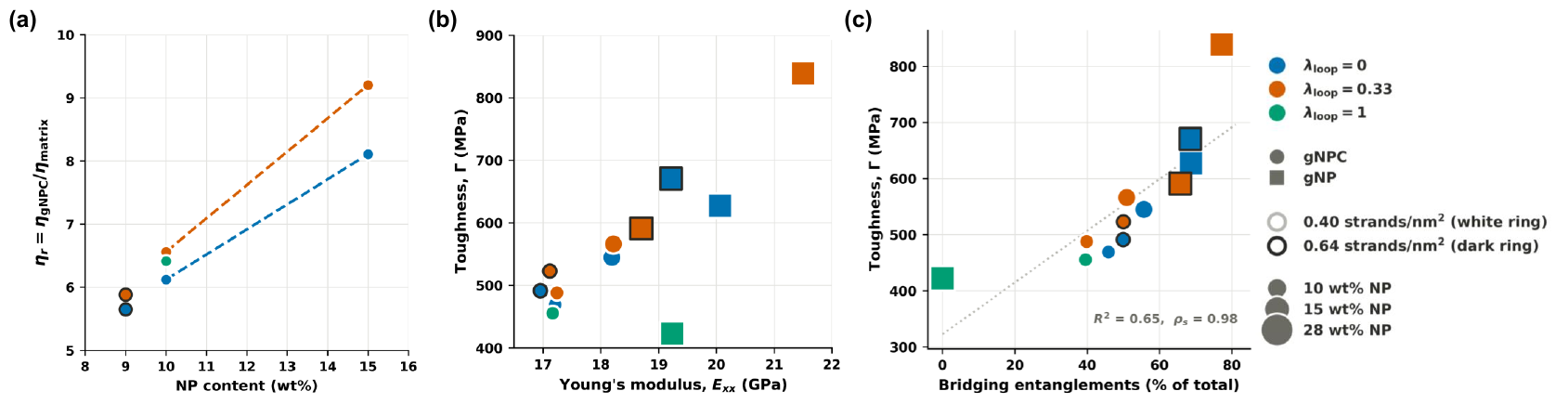}
    \caption{(a) Relative viscosity of all gNPCs using the modified Einstein relation. Toughness against (b) Young's modulus and (c) the bridging-entanglement (inter-gNP $+$ graft-matrix) share of the total entanglements, for all twelve systems. Marker color denotes \(\lambda_{\text{loop}}\), shape denotes system, the outer ring denotes strand density, and marker size denotes nanoparticle content. Correlation analysis of all twelve systems using their system-averaged values gives \(R^2 = 0.65\) and Spearman rank correlation \(\rho_s = 0.98\).}
    \label{Fig5}
\end{figure}

Here \(\phi_{\text{NP}}\) is the particle volume fraction, \(D\) the particle diameter, and \(R_{g,\text{eff}}\) the mass-weighted effective graft size, all defined in the Supporting Information. Graft topology enters only through \(R_{g,\text{eff}}\), capturing the hydrodynamic contribution of the graft conformation and swelling. \(\eta_r\) reports how far the corona reaches into the matrix and correlates with the interfacial miscibility of the grafts and matrix. Loop/Linear-gNPC consistently exhibits the highest relative viscosity, with a more pronounced enhancement of 9.21 against 8.10 for Linear-gNPC at 15 NP wt\% (Figure~\ref{Fig5}a). Loop threading by matrix chains promotes more swollen loop conformations, consistent with the enhanced graft--matrix entanglements observed above.\\

In conclusion, crosslinking linear grafts into non-concatenated loops on NPs offers a distinct route to mechanical reinforcement without increasing the grafted mass. At a strand density of 0.40 strands/nm\(^2\), blending loop and linear grafts (\(\lambda_{\text{loop}}=0.33\)) enhances the toughness of gNPs by 34\% compared with Linear-gNP, despite having approximately half as many inter-gNP entanglements per chain. This counterintuitive finding highlights the importance of the nature and spatial distribution of entanglements over their abundance alone.

The mechanical advantage of loop grafts emerges from the competition between inter-particle threading and intra-particle entanglement formation. While matrix removal promotes threading between grafts on neighboring NPs, increasing strand density favors intra-particle entanglements in Loop/Linear-gNP, diminishing its toughness advantage despite the additional grafted polymer. Figure~\ref{Fig5}b shows the stiffness-toughness Ashby plane of the gNPs and gNPCs together, which span a factor of 2.0 in toughness and only 1.3 in modulus. These findings highlight the opportunity to tune post-yield behavior and toughness in glassy nanocomposites through graft topology and interfacial entanglements and threading while producing relatively modest changes in stiffness.

Remarkably, the toughness exhibits a strong monotonic relationship with the bridging entanglement fraction (inter--gNP \(+\) graft--matrix) across all twelve systems (\(R^2 = 0.65\), Spearman rank correlation \(\rho_s = 0.98\); Figure~\ref{Fig5}c, Figure~S8b,c,d) and even when gNPCs are considered alone (\(\rho_s = 0.93\)). This fraction reflects the potential to establish load-bearing pathways between nanoparticles and provides a unified structure–property descriptor for the mechanical reinforcement of both matrix-mediating nanocomposites and matrix-free gNP assemblies. 

Our findings establish graft topology as an additional design variable for engineering mechanically effective entanglement networks in polymer nanocomposites. Beyond conventional strategies that regulate the amount and distribution of polymer at particle interfaces, mixing graft topologies enables the introduction of topological constraints through loop--linear threading. This opens opportunities for designing dynamically heterogeneous interfaces with tailored mechanical properties by controlling not simply how extensively polymer chains entangle, but where and how these entanglements form.


\section*{Acknowledgements}

Sinan Keten and Sri Maddukuri acknowledge funding from the National Science Foundation (award number DMR-2226081) and Army Research Office (award number W911NF2210287). The authors also acknowledge support of a supercomputing grant from the Quest High Performance Computing Center at Northwestern University. 


\section*{Supporting information}

The data supporting this article have been included as an appendix. 



\clearpage
\onecolumn
\setcounter{figure}{0}
\setcounter{table}{0}
\setcounter{equation}{0}
\renewcommand{\thefigure}{S\arabic{figure}}
\renewcommand{\thetable}{S\arabic{table}}
\renewcommand{\theequation}{S\arabic{equation}}

\begin{center}
{\sffamily\Large\textbf{Supporting Information}}\\[1.2ex]
{\sffamily\large\textbf{Loop-linear graft blend improves the mechanical properties of polymer nanocomposites}}\\[1.5ex]
{\sffamily Sri Maddukuri, Pinar Akcora, and Sinan Keten$^{\ast}$}
\end{center}
\rule{\textwidth}{1.5pt}

\section{Coarse--grained modeling}

We perform molecular dynamics (MD) simulations using the Large-scale Atomic/Molecular Massively Parallel Simulator (LAMMPS) in real units \cite{1} and follow the same modeling and equilibration approach as in our previous work on the conformational swelling and miscibility of brushes with loops.\cite{maddukuri2026} The polymer is represented with the chemistry-specific, two-bead-per-monomer coarse-grained (CG) model of poly(methyl methacrylate) developed by Hsu et al.,\cite{2} in which a backbone bead carries the methacrylate group at \(85.1~\text{g}/\text{mol}\) and a side group bead the methyl group at \(15~\text{g}/\text{mol}\), giving a monomer molecular weight of \(100.1~\text{g}/\text{mol}\).\cite{3} The bond interactions are characterized with the harmonic bond style, the angle potentials with hybrid analytical functions, and the dihedrals with a multi-harmonic potential. The non-bonded interactions are characterized by a Gromacs-style 12--6 shifted Lennard-Jones (LJ) potential of the form:

\begin{equation}
  U_{\text{nonbond}}(r)
  = 4\,\varepsilon \left[
      \left(\frac{\sigma}{r}\right)^{12}
      - \left(\frac{\sigma}{r}\right)^{6}
    \right]
    + S_{\mathrm{LJ}}(r)
  \label{eqn:S_lj}
\end{equation}

The smoothing function \(S_{\mathrm{LJ}}(r)\) gradually reduces both the force and the energy to zero between an inner cutoff of \(12~\text{\AA}\) and an outer cutoff of \(15~\text{\AA}\). Full details of the force-field parameters are provided by Hsu et al.\cite{2} An integration timestep of \(4~\text{fs}\) was used for this CG model. The model is thermomechanically consistent with PMMA, reproducing its experimental density, chain statistics and glass transition behavior,\cite{2} so that the design parameters used here -- grafting density, chain length and NP size -- carry physical units.

The nanoparticle (NP) is modeled as a rigid, hollow sphere of fixed radius \(2~\text{nm}\) composed of surface beads, each with a molecular weight of \(144.16~\text{g}/\text{mol}\), to reproduce a silica density of \(2~\text{g}/\text{cm}^3\). The surface beads are arranged using the Fibonacci sphere algorithm to obtain a uniform distribution over the sphere, and are held intact as a whole using the \texttt{rigid/nvt} fix in LAMMPS during equilibration. The LJ parameters for the silica surface beads are \(\varepsilon = 2~\text{kcal}/\text{mol}\) and \(\sigma = 4~\text{\AA}\), so that the silica--PMMA monomer interaction strength is twice the monomer--monomer interaction strength, reproducing the chemistry of the system as observed in previous simulation and experimental studies.\cite{3,37} These parameters also ensure that monomers do not phase into the NP sphere during equilibration and that the NPs remain farther apart than the cutoff distance.\cite{39}

A select number of surface beads, again chosen using the Fibonacci sphere algorithm, serve as covalent tethering sites, anchoring one end for a linear graft and both ends for a non-concatenated loop graft. For each loop graft, the two grafting sites are selected as the nearest available pair, so that closure does not force the loop to span the particle. Among the available sites, those carrying loops are selected at random, reflecting the stochastic nature of the thiol--ene click reaction in experiments,\cite{59} but it is also ensured that the linear grafts and loops are well intermixed.

\section{Equilibration and uniaxial tensile loading protocol}

The polymer chains are equilibrated to allow conformational relaxation and relieve residual stresses before mechanical testing. The equilibration is organized into three sequential phases: generation, cyclic equilibration, and controlled cooling.\cite{73} In the generation phase, a soft interatomic cosine potential under an isothermal-isochoric (NVT) ensemble was applied for \(0.4~\text{ns}\) at \(1000~\text{K}\) to remove the structural artifacts introduced by the initial self-avoiding random-walk chain construction. A series of isothermal-isobaric (NPT) runs then relieved the residual stress and brought the system to the target pressure of \(1~\text{atm}\) at \(1000~\text{K}\): \(8~\text{ns}\) at \(100~\text{atm}\), then \(10~\text{atm}\), then \(1~\text{atm}\), with \(8~\text{ns}\) of equilibration at each step, followed by a final \(8~\text{ns}\) run at \(1~\text{atm}\) to let the density, volume, pressure and temperature plateau.

\begin{sidewaystable}[htbp]
  \caption{Composition of the twelve simulated systems. Each nanoparticle carries grafts tethered at surface sites: a linear graft occupies one site, a non-concatenated loop graft occupies two, so the strand density fixes the grafted mass per particle while $\lambda_{\mathrm{loop}}$ redistributes it. $\lambda_{\mathrm{loop}}$ is the loop graft fraction on a chain basis (loop chains / total graft chains). $N$ is the number of monomers per chain. gNPC systems contain free matrix chains of $N = 50$; gNP systems are matrix-free. All nanoparticles are rigid spheres of 2~nm radius.\\}
  \label{tbl:S1}
  \footnotesize
  \centering
  \begin{tabular}{llccccccccccccc}
    \toprule
    & & \multicolumn{2}{c}{Linear grafts} & \multicolumn{2}{c}{Loop grafts} & \multicolumn{2}{c}{Per NP} & & {Loop graft} & \multicolumn{2}{c}{Graft density} & & \multicolumn{2}{c}{NP loading} \\
    
    \cmidrule(lr){3-4} \cmidrule(lr){5-6} \cmidrule(lr){7-8} \cmidrule(lr){11-12} \cmidrule(lr){14-15}
    
    Architecture & Host & $f_{\mathrm{L}}$ & $N_{\mathrm{L}}$ & $f_{\mathrm{O}}$ & $N_{\mathrm{O}}$ & sites & chains & \shortstack{Matrix\\ chains} & \shortstack{fraction \\ $\lambda_{\mathrm{loop}}$} & \shortstack{strands\\ nm$^{-2}$} & \shortstack{chains\\ nm$^{-2}$} & \shortstack{Monomers\\ per NP} & wt\% & $\phi_{\mathrm{NP}}$ \\
    \midrule
    \multicolumn{15}{l}{\textit{0.40 strands/nm$^2$}} \\
    Linear & gNPC & 20 & 50 & 0 & -- & 20 & 20 & 200 & 0.00 & 0.40 & 0.40 & 1000 & 10.3 & 0.094 \\
    Loop/Linear & gNPC & 10 & 50 & 5 & 100 & 20 & 15 & 200 & 0.33 & 0.40 & 0.30 & 1000 & 10.3 & 0.094 \\
    Loop & gNPC & 0 & -- & 10 & 100 & 20 & 10 & 200 & 1.00 & 0.40 & 0.20 & 1000 & 10.3 & 0.094 \\
    \addlinespace[2pt]
    Linear & gNPC & 20 & 50 & 0 & -- & 20 & 20 & 100 & 0.00 & 0.40 & 0.40 & 1000 & 15.2 & 0.136 \\
    Loop/Linear & gNPC & 10 & 50 & 5 & 100 & 20 & 15 & 100 & 0.33 & 0.40 & 0.30 & 1000 & 15.2 & 0.136 \\
    \addlinespace[2pt]
    Linear & gNP & 20 & 50 & 0 & -- & 20 & 20 & 0 & 0.00 & 0.40 & 0.40 & 1000 & 28.7 & 0.246 \\
    Loop/Linear & gNP & 10 & 50 & 5 & 100 & 20 & 15 & 0 & 0.33 & 0.40 & 0.30 & 1000 & 28.7 & 0.247 \\
    \addlinespace[2pt]
    Loop & gNP & 0 & -- & 10 & 100 & 20 & 10 & 0 & 1.00 & 0.40 & 0.20 & 1000 & 28.7 & 0.248 \\
    \midrule
    \multicolumn{15}{l}{\textit{0.64 strands/nm$^2$}} \\
    Linear & gNPC & 32 & 50 & 0 & -- & 32 & 32 & 200 & 0.00 & 0.64 & 0.64 & 1600 & 9.0 & 0.082 \\
    Loop/Linear & gNPC & 16 & 50 & 8 & 100 & 32 & 24 & 200 & 0.33 & 0.64 & 0.48 & 1600 & 9.0 & 0.082 \\
    \addlinespace[2pt]
    Linear & gNP & 32 & 50 & 0 & -- & 32 & 32 & 0 & 0.00 & 0.64 & 0.64 & 1600 & 20.1 & 0.178 \\
    Loop/Linear & gNP & 16 & 50 & 8 & 100 & 32 & 24 & 0 & 0.33 & 0.64 & 0.48 & 1600 & 20.1 & 0.178 \\
    \bottomrule
  \end{tabular}

  \vspace{10pt}
  \raggedright\footnotesize
  $f_{\mathrm{L}}$, $f_{\mathrm{O}}$: linear and loop grafts per NP. Sites per NP $= f_{\mathrm{L}} + 2f_{\mathrm{O}}$; chains per NP $= f_{\mathrm{L}} + f_{\mathrm{O}}$. Graft beads per NP $= f_{\mathrm{L}}N_{\mathrm{L}} + f_{\mathrm{O}}N_{\mathrm{O}}$, constant for a fixed strand density.
\end{sidewaystable}

\clearpage

In the cyclic equilibration phase a total of \(1.5~\mu\text{s}~(1500~\text{ns})\) at \(1~\text{atm}\) and at an elevated temperature of \(1000~\text{K}\) is implemented as 75 cycles of alternating ensembles. Each \(18~\text{ns}\) in NVT followed by \(2~\text{ns}\) in NPT \((75 \times [18 + 2] = 1500~\text{ns})\). The elevated temperature accelerates relaxation kinetics and allows chains to approach their free-energy minima more quickly.\cite{3} The short NPT runs interleaved between the longer NVT runs allow the cell size and density to adjust, relieving residual pressure and letting the chains adopt more relaxed conformations.

The controlled cooling phase was performed in the NPT ensemble at \(1~\text{atm}\) to bring the system from \(1000~\text{K}\) to \(300~\text{K}\) on a five-step schedule: (i) \(20~\text{ns}\) at \(1000~\text{K}\), (ii) linear cooling to \(600~\text{K}\) over \(20~\text{ns}\), (iii) a \(20~\text{ns}\) hold at \(600~\text{K}\), (iv) cooling to \(300~\text{K}\) over \(20~\text{ns}\), and (v) a \(20~\text{ns}\) stabilization at \(300~\text{K}\) and \(1~\text{atm}\) to settle the density and box dimensions. Across the three phases, a total of \(1.6324~\mu\text{s}~(1632.4~\text{ns})\) of relaxation was carried out to minimize kinetic trapping and facilitate conformational relaxation and entanglement formation among graft and matrix chains. Throughout, a momentum correction was applied every 10 timesteps to remove net drift, which matters particularly at low grafting densities, without damping internal motions or impeding conformational relaxation.\cite{3}

Uniaxial tensile deformation was then applied along the \(x\) direction at a strain rate of \(2.5 \times 10^8~\text{s}^{-1}\), which is sufficient to capture the onset of small voids bridged by load-bearing craze fibrils.\cite{42,43,44,45,46,73} Lower strain rates are computationally expensive, so this value was chosen as a compromise,\cite{73} and the qualitative mechanical response of gNPs is largely preserved when the strain rate is varied from low to moderate values.\cite{4,39} The cross-sectional area was held constant during deformation, so that the response of a small representative volume was examined, in which crazing of the entangled grafts and matrix occurs within a localized region while the surrounding bulk-like material remains relatively undeformed unless drawn into the craze.\cite{4,42,46} The bond-break feature that mimics chain scission was not enabled because the graft and matrix chains are shorter than their experimental counterparts, with \(N / N_e < 4\),\cite{46} so the only failure mechanism is chain pullout until final failure.\cite{5} Three independent trials were run for each of the twelve systems, and the deformation sequences are shown below.

\section{Formulations of mechanical properties}

The Young’s modulus, \(E_{xx}\), is obtained from the slope of the initial linear regime up to \(\varepsilon_{xx} \leq 0.02\) for all materials. 
The toughness, \(\Gamma\), is defined as the energy absorbed per unit volume during tensile deformation and is computed by integrating the stress–strain response up to the failure strain, \(\varepsilon_f\). The failure strain is the strain at which the stress reaches zero. 
The peak stress, \(\sigma_{\max}\), is the maximum axial stress attained during tensile deformation. The flow stress, \(\overline{\sigma}_{0.4-0.8}\), is obtained by averaging the axial stress over \(0.4\leq\varepsilon_{xx}\leq0.8\), corresponding to the post-yield deformation regime characterized by fibril formation and void growth, before progressive chain pullout.

\section{Pre-processing for Z1$+$ entanglement analysis}

The rigid nanoparticles were meshed before the entanglement analysis with the Z1+ algorithm.\cite{13} Each surface bead is connected to a neighboring bead to form a dumbbell-like pair, thereby defining a confining shell that acts as a fixed rigid obstacle. This modification excludes the polymer chains from penetrating the nanoparticle volume during the minimization, and so preserves physically realistic topological constraints. In contrast, previous studies often removed the NP or the star-polymer core and treated individual arms or grafts as independent linear chains, which can lead to unphysical contour minimization through the NP volume.\cite{5, 39,43} The meshing and rigid-body construction approach is derived from the supplementary code, Zmesh, provided in the Z1+ repository.\cite{13}

Following implementation of the Z1+ algorithm, the normalized total number of entanglements in the system after equilibration is assigned to one of four mutually exclusive categories according to the pair of chains it joins: inter-gNP, between grafts on different particles; intra-gNP, between grafts on the same particle; graft--matrix, between a graft and a free matrix chain; and matrix--matrix, between two free matrix chains. The four categories sum to the total entanglements per chain, and the shares quoted in the main text are percentages of that total.

\newpage
\begin{figure}[H]
    \centering
    \includegraphics[width=400pt]{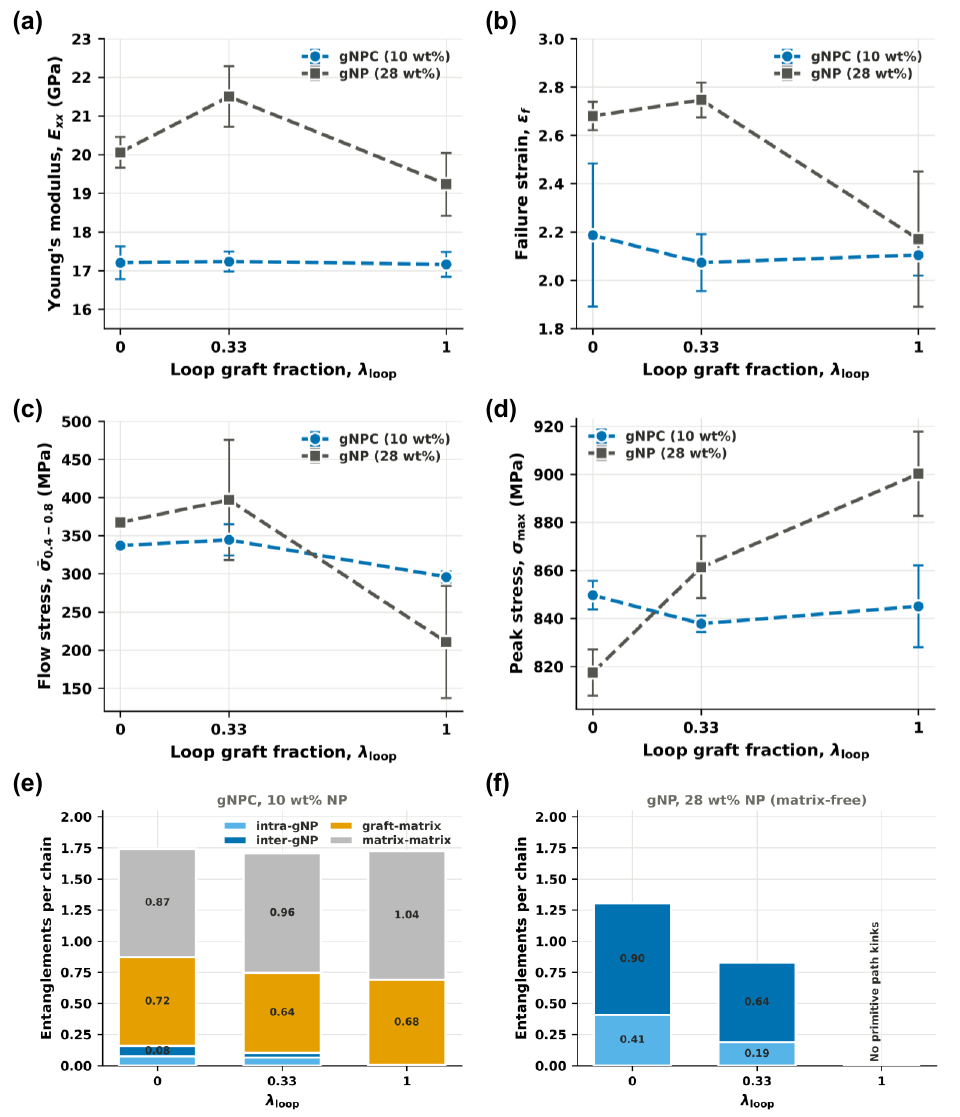}
    \caption{Properties omitted from Figure~1, for all three architectures, \(\lambda_{\text{loop}} = 0\), 0.33 and 1 at 0.40 strands/nm\(^2\). (a) Modulus \(E\), (b) failure strain \(\varepsilon_f\), (c) flow stress, and (d) peak stress \(\sigma_{\max}\) against \(\lambda_{\text{loop}}\) for both systems. Entanglements per chain by category, for (e) gNPCs at 10 NP wt\% and (f) gNPs at 28 NP wt\%.}
    \label{SI1}
\end{figure}

\newpage
\begin{figure}[H]
    \centering
    \includegraphics[width=450pt]{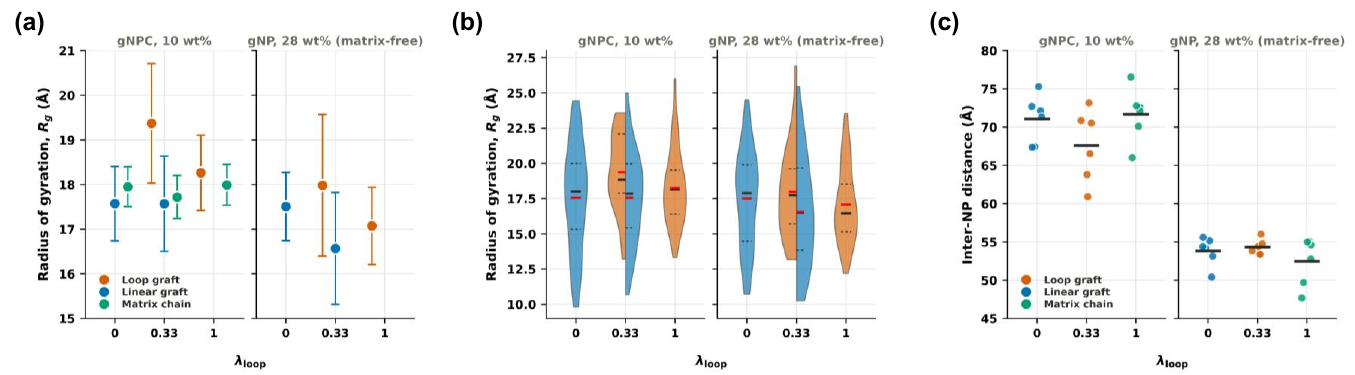}
    \caption{Graft conformations and interparticle spacing for \(\lambda_{\text{loop}} = 0\), 0.33 and 1 at 0.40 strands/nm\(^2\). (a) Radius of gyration \(R_g\) by chain type with 95\% confidence interval (CI) of the mean, (b) Violin plots of chain-to-chain \(R_g\) distribution with median and quartiles (black) and mean (red) and (c) inter-NP distance distributions and mean.}
    \label{SI2}
\end{figure}

\section{Conformation analysis for the effect of loop graft fraction}

The effective graft size $R_{g,\mathrm{eff}}$ is the mass-weighted root-mean-square radius of gyration of the graft population, eqn~\ref{eqn:S_effRg}.

\begin{equation}
  R_{g,\mathrm{eff}} = \left[ \frac{f_{\mathrm{L}} N_{\mathrm{L}} \langle R_g^2 \rangle_{\mathrm{Lin}} + f_{\mathrm{O}} N_{\mathrm{O}} \langle R_g^2 \rangle_{\mathrm{Loop}}}{f_{\mathrm{L}} N_{\mathrm{L}} + f_{\mathrm{O}} N_{\mathrm{O}}} \right]^{1/2}
  \label{eqn:S_effRg}
\end{equation}
\\
The influence of graft topology on graft conformation differs between gNPs and gNPCs. In gNPCs, the loop-bearing coronas are conformationally swollen, \(R_{g,\mathrm{eff}} = 18.74\) and \(18.44~\text{\AA}\) at \(\lambda_{\text{loop}} = 0.33\) and 1, against \(17.96~\text{\AA}\) at \(\lambda_{\text{loop}} = 0\) (Table~\ref{tbl:S2}). In matrix-free gNP assemblies, loop grafts swell only at \(\lambda_{\text{loop}} = 0.33\), and the loop relaxes toward the compact conformation of a non-concatenated ring at \(\lambda_{\text{loop}} = 1.0\) (Figure~\ref{SI2}). The inter-NP distance distributions are set by particle content rather than graft topology, since all three architectures carry the same grafted mass at the same loading.

\clearpage

\newpage
\begin{figure}[H]
    \centering
    \includegraphics[width=400pt]{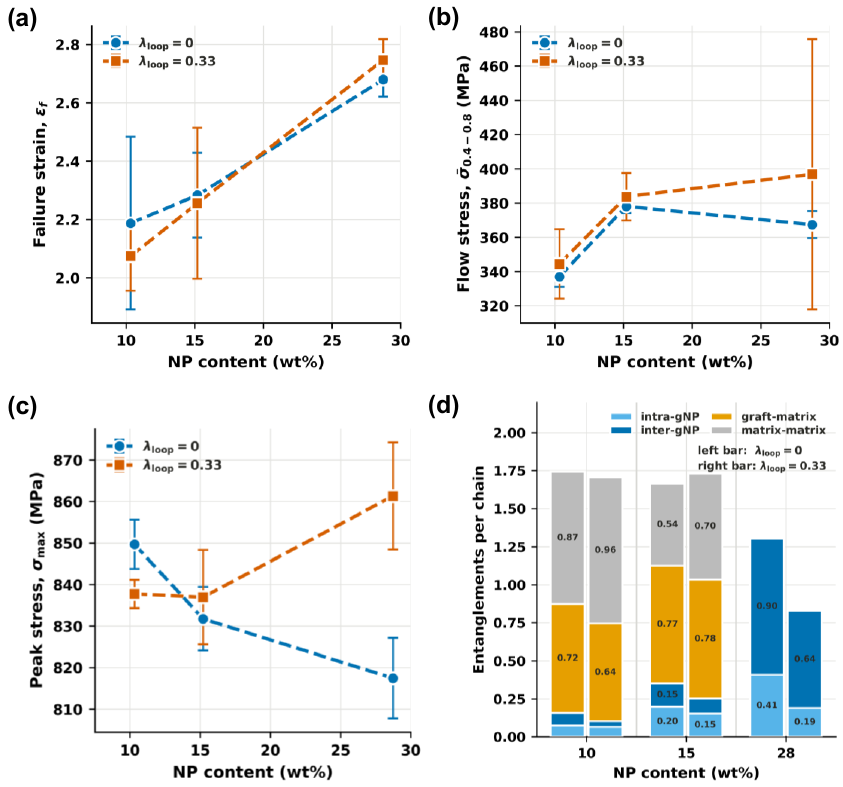}
    \caption{Properties omitted from Figure~2. (a) Failure strain \(\varepsilon_f\), (b) flow stress and (c) peak stress \(\sigma_{\max}\) against nanoparticle content. (d) Entanglements per chain by category for \(\lambda_{\text{loop}} = 0\) and 0.33.}
    \label{SI3}
\end{figure}

\newpage
\begin{figure}[H]
    \centering
    \includegraphics[width=450pt]{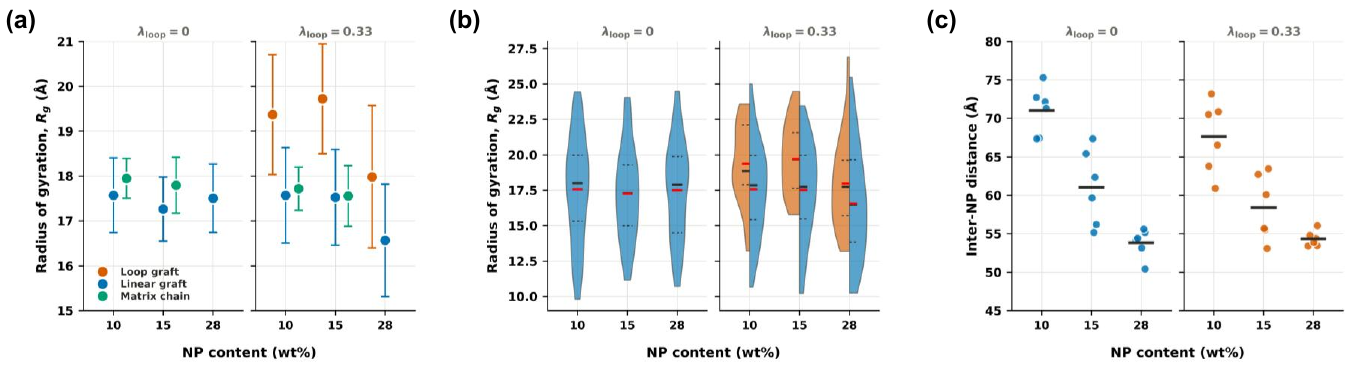}
    \caption{Graft conformations and interparticle spacing against nanoparticle content. (a) Radius of gyration \(R_g\) by chain type with 95\% confidence interval (CI) of the mean, (b) Violin plots of chain-to-chain \(R_g\) distribution with median and quartiles (black) and mean (red) and (c) inter-NP distance distributions and mean.}
    \label{SI4}
\end{figure}

\section{Conformation analysis for the effect of NP content}

As the NP content increases from 10 to 15 wt\%, \(R_{g,\mathrm{eff}}\) of Linear-gNPC decreases from 17.96 to \(17.56~\text{Å}\), while that of Loop/Linear-gNPC increases marginally from 18.74 to \(18.89~\text{Å}\) (Table~\ref{tbl:S2}). The larger effective graft size of Loop/Linear-gNPC at both loadings is consistent with the presence of additional topological constraints arising from linear–loop threading. Upon complete matrix removal (28 NP wt\%), the effective graft size of Loop/Linear-gNP decreases to \(17.66~\text{Å}\), suggesting that matrix chains contribute to higher conformational swelling observed in Loop/Linear-gNPC. The inter-NP distance distributions shift to shorter separations and narrow with increasing NP content (Figure~\ref{SI4}), favoring interpenetration between neighboring coronas. At a given NP content, the two architectures exhibit similar interparticle spacing, suggesting that their differences in toughness originate primarily from the nature and distribution of entanglements rather than particle proximity alone.

\clearpage

\newpage
\begin{figure}[H]
    \centering
    \includegraphics[width=400pt]{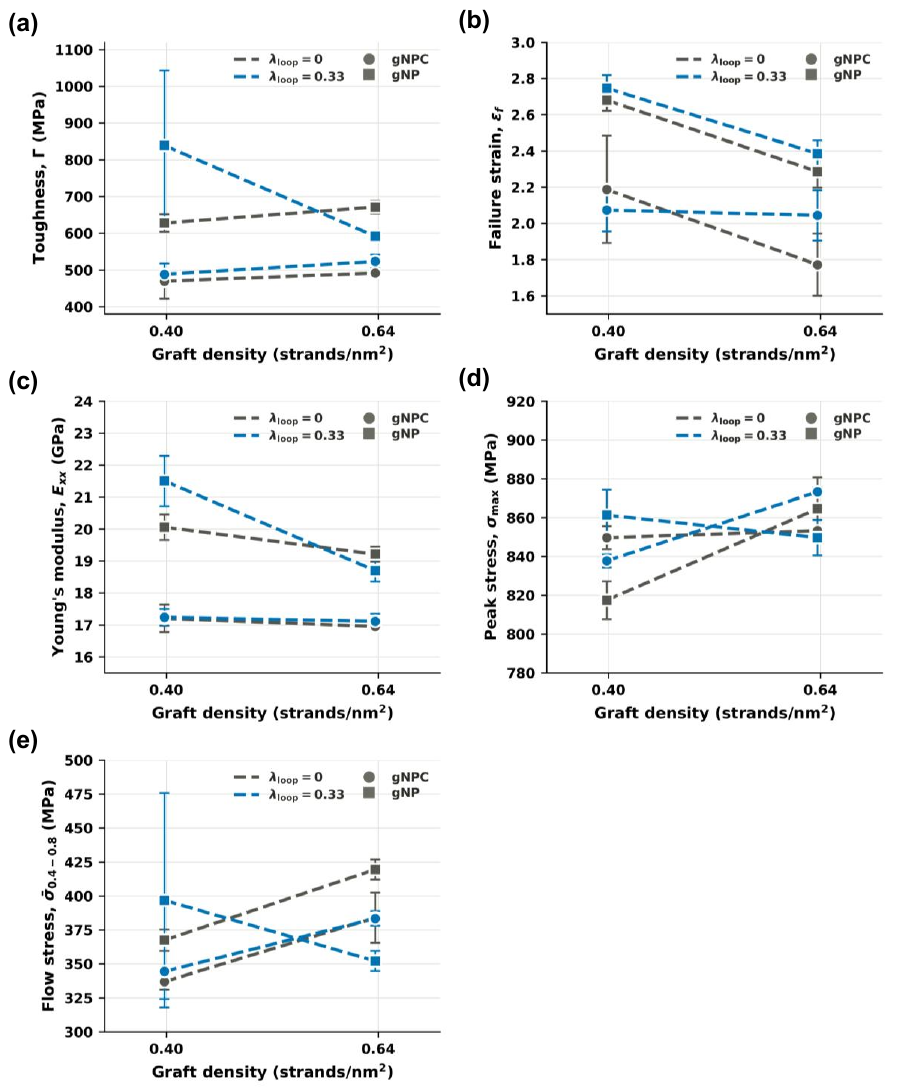}
    \caption{All five mechanical properties against strand density for the architectures in Figure~3a,b. (a) Toughness \(\Gamma\), (b) failure strain \(\varepsilon_f\), (c) modulus \(E\), (d) peak stress \(\sigma_{\max}\) and (e) flow stress.}
    \label{SI5}
\end{figure}

\newpage
\begin{figure}[H]
    \centering
    \includegraphics[width=450pt]{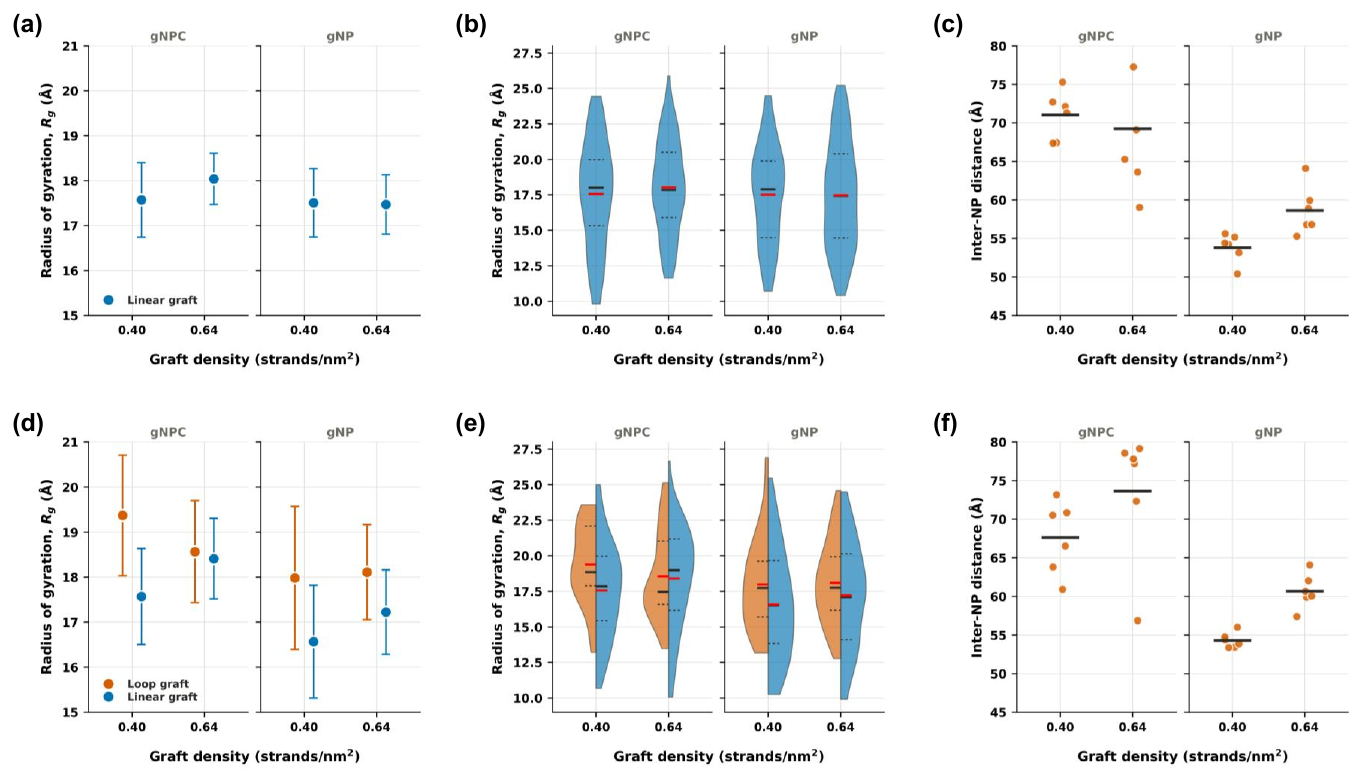}
    \caption{Graft conformations and interparticle spacing against strand density. (a--c) The linear architectures, \(\lambda_{\text{loop}} = 0\), and (d--f) the loop/linear architectures, \(\lambda_{\text{loop}} = 0.33\). (a,d) Radius of gyration \(R_g\) by chain type with 95\% confidence interval (CI) of the mean, (b,e) Violin plots of chain-to-chain \(R_g\) distribution with median and quartiles (black) and mean (red) and (c,f) inter-NP distance distributions and mean.}
    \label{SI6}
\end{figure}

\section{Conformation analysis for the effect of grafting density}

In gNPCs, \(R_{g,\mathrm{eff}}\) of Linear-gNPC increases from 17.96 to \(18.33~\text{Å}\) between 0.40 and 0.64 strands/nm², whereas that of Loop/Linear-gNPC changes only marginally from 18.74 to \(18.78~\text{Å}\) (Table~\ref{tbl:S2}). Consequently, the difference in effective graft size between the two architectures decreases at the higher strand density. In gNPs, \(R_{g,\mathrm{eff}}\) remains nearly unchanged for both architectures. Increasing strand density reduces the NP content and shifts the inter-NP distance distributions to larger separations (Figure~\ref{SI6}). Despite similar changes in interparticle spacing and effective graft size, the inter-gNP entanglement fraction decreases more substantially in Loop/Linear-gNP than in Linear-gNP. This architectural dependence suggests that increasing strand density influences the preferential entanglement partners of grafts, rather than substantially altering their effective conformational dimensions.

\clearpage

\newpage
\begin{figure}[H]
    \centering
    \includegraphics[width=400pt]{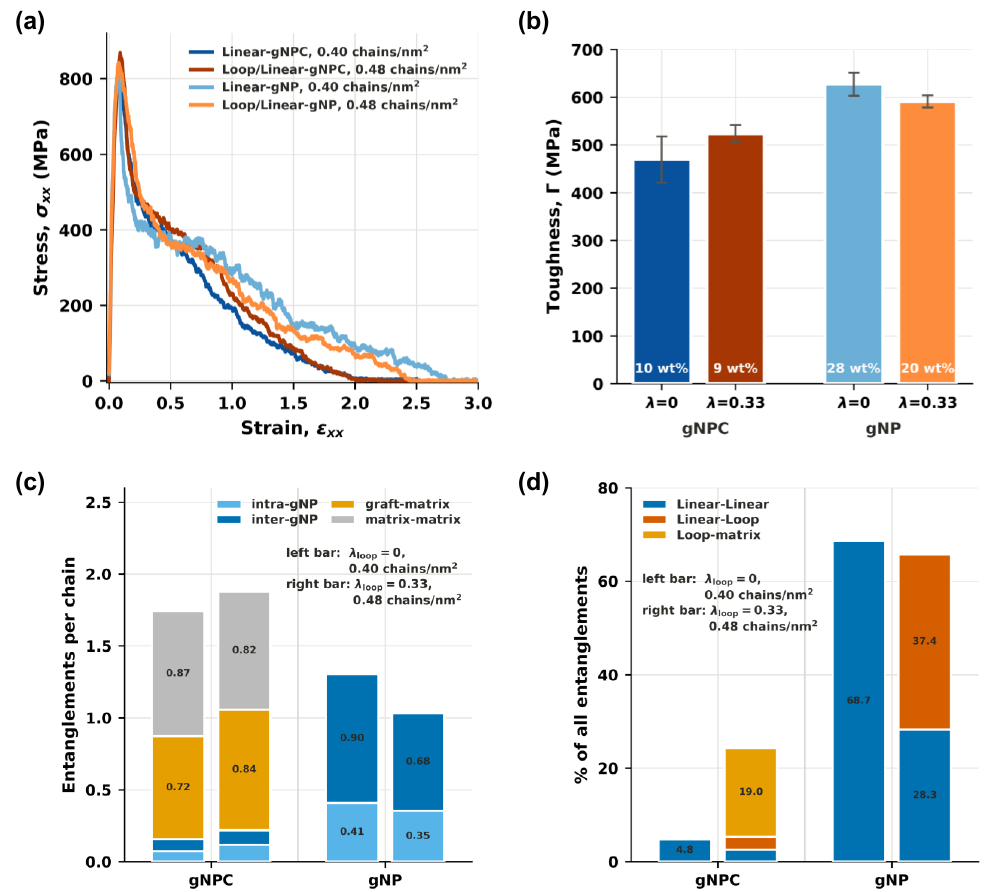}
    \caption{Architectures \(\lambda_{\text{loop}} = 0\) and 0.33 compared at nearly matched chain density. (a) Stress--strain response, (b) toughness with the nanoparticle content labeled on each bar, (c) entanglements per chain by category, and (d) percentage shares of linear--linear and linear--loop inter-gNP entanglements and loop--matrix entanglements relative to the total entanglements.}
    \label{SI7}
\end{figure}

\clearpage

\section{Hydrodynamic contribution}

Relative viscosity, $\eta_r$, is a ratio of the grafted composite to the pure matrix and is therefore defined only for the gNPCs. The $\eta_r$ follows from the modified Einstein equation, eqn~\ref{eqn:S_visco}.\cite{27,28,69}

\begin{equation}
  \eta_r = \frac{\eta_{\mathrm{gNPC}}}{\eta_{\mathrm{matrix}}}
    = 1 + 2.5\,\phi_{\mathrm{NP}} \left( 1 + \frac{4 R_{g,\mathrm{eff}}}{D} \right)^3
  \label{eqn:S_visco}
\end{equation}

Where $R_{g,eff}$ is computed from eqn~\ref{eqn:S_effRg} and $\phi_{\mathrm{NP}}$ is the volume fraction of NP with a fixed diameter of $D = 40$~\AA.

\begin{table}[htbp]
  \caption{Relative viscosity from the modified Einstein relation, with the effective radius of
gyration from the mixing rule.}
  \label{tbl:S2}
  \small
  \centering
  \begin{tabular}{llcccccccc}
    \toprule
    & & & & \multicolumn{2}{c}{Linear grafts} & \multicolumn{2}{c}{Loop grafts} & & \\
    \cmidrule(lr){5-6} \cmidrule(lr){7-8}
    Architecture & Host & wt\% & $\phi_{\mathrm{NP}}$ & $f_{\mathrm{L}}$ & $N_{\mathrm{L}}$ & $f_{\mathrm{O}}$ & $N_{\mathrm{O}}$ & $R_{g,\mathrm{eff}}$ (\AA) & $\eta_r$ \\
    \midrule
    \multicolumn{10}{l}{\textit{0.40 strands/nm$^2$}} \\
    \midrule
    Linear & gNPC & 10.3 & 0.094 & 20 & 50 & 0 & -- & 17.96 & 6.12 \\
    Loop/Linear & gNPC & 10.3 & 0.094 & 10 & 50 & 5 & 100 & 18.74 & 6.57 \\
    Loop & gNPC & 10.3 & 0.094 & 0 & -- & 10 & 100 & 18.44 & 6.41 \\
    \addlinespace[2pt]
    Linear & gNPC & 15.2 & 0.136 & 20 & 50 & 0 & -- & 17.56 & 8.10 \\
    Loop/Linear & gNPC & 15.2 & 0.136 & 10 & 50 & 5 & 100 & 18.89 & 9.21 \\
    \midrule
    \multicolumn{10}{l}{\textit{0.64 strands/nm$^2$}} \\
    \midrule
    Linear & gNPC & 9.0 & 0.082 & 32 & 50 & 0 & -- & 18.33 & 5.65 \\
    Loop/Linear & gNPC & 9.0 & 0.082 & 16 & 50 & 8 & 100 & 18.78 & 5.88 \\
    \bottomrule
  \end{tabular}

  \vspace{10pt}
  \raggedright\small
  $f_{\mathrm{L}}$, $f_{\mathrm{O}}$: number of linear and loop grafts per NP. Values are means over the three trials. 
\end{table}

The Loop/Linear-gNPCs carry the higher relative viscosity at every condition, \(\eta_r = 6.57\) against 6.12 at 10.3 wt\%, 9.21 against 8.10 at 15.2 wt\%, and 5.88 against 5.65 at 9.0 wt\% (Table~\ref{tbl:S2}). Eqn~\ref{eqn:S_visco} depends on the architecture only through \(R_{g,\mathrm{eff}}\), so \(\eta_r\) carries no information beyond the graft size and the NP volume fraction. The rise of relative viscosity from 10.3 to 15.2 wt\% is therefore driven by \(\phi_{\mathrm{NP}}\), while the separation between the two architectures at a fixed loading reflects the larger corona of the blend. 

\newpage
\begin{figure}[H]
    \centering
    \includegraphics[width=450pt]{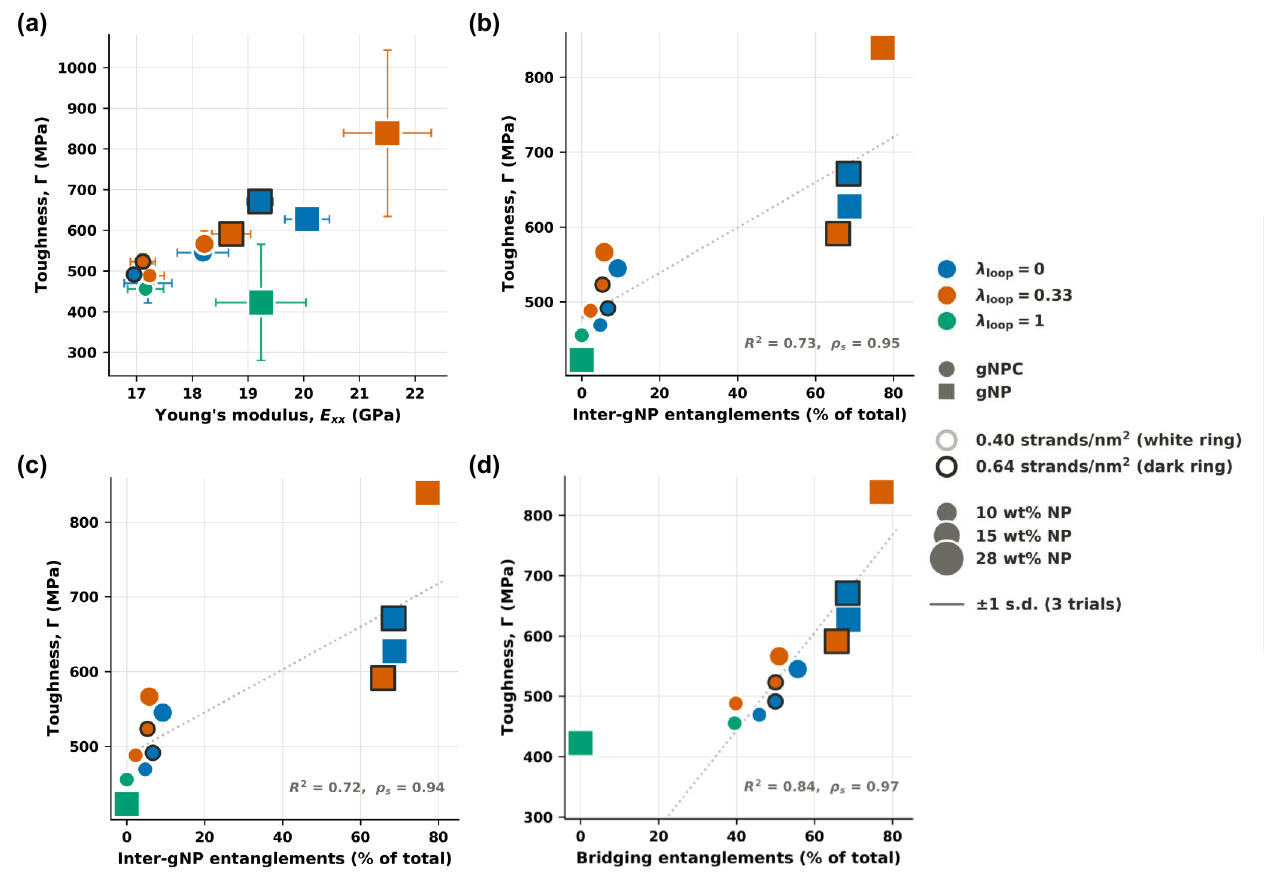}
    \caption{(a) Toughness against Young's modulus for all twelve systems, with error bars of one standard deviation over three independent trials. (b) Toughness against the inter-gNP share alone, compared with the bridging-entanglement percentage share used in Figure~4c of the main text. Toughness against the (c) inter-gNP share and (d) bridging entanglement share for eleven systems, excluding Loop-gNP from the correlation analyses because it has zero entanglements.}
    \label{SI8}
\end{figure}

Inter-gNP entanglements alone account for less than approximately 9\% of the total entanglements in gNPCs, with Loop-gNPC exhibiting no inter-gNP entanglements despite the presence of loop–matrix threading (Figure S8b). Including graft–matrix entanglements extends this range to approximately 40–56\% for the seven gNPCs (Figure~4c). The Spearman rank correlation between toughness and the entanglements improves from \(\rho_s=0.79\) when considering inter-gNP entanglements alone to \(\rho_s=0.93\) when including graft–matrix entanglements. This improvement highlights the importance of accounting for potential matrix-mediated load-bearing pathways in addition to direct interparticle connectivity. The bridging-entanglement share therefore serves as a common structure–property descriptor for both gNPs and gNPCs.

Excluding Loop-gNP, for which no entanglements are detected, improves the coefficient of determination from \(R^2=0.65\) to 0.84 while retaining a strong monotonic relationship (\(\rho_s=0.97\)) with bridging entanglement share. Across these eleven systems, the bridging-entanglement percentage correlates more strongly with toughness (\(R^2=0.84\), \(\rho_s=0.97\)) than the inter-gNP entanglement percentage alone (\(R^2=0.72\), \(\rho_s=0.94\)), demonstrating the robustness of the proposed structure–property relationship.

\clearpage

\newpage
\begin{figure}[H]
    \centering
    \includegraphics[width=450pt]{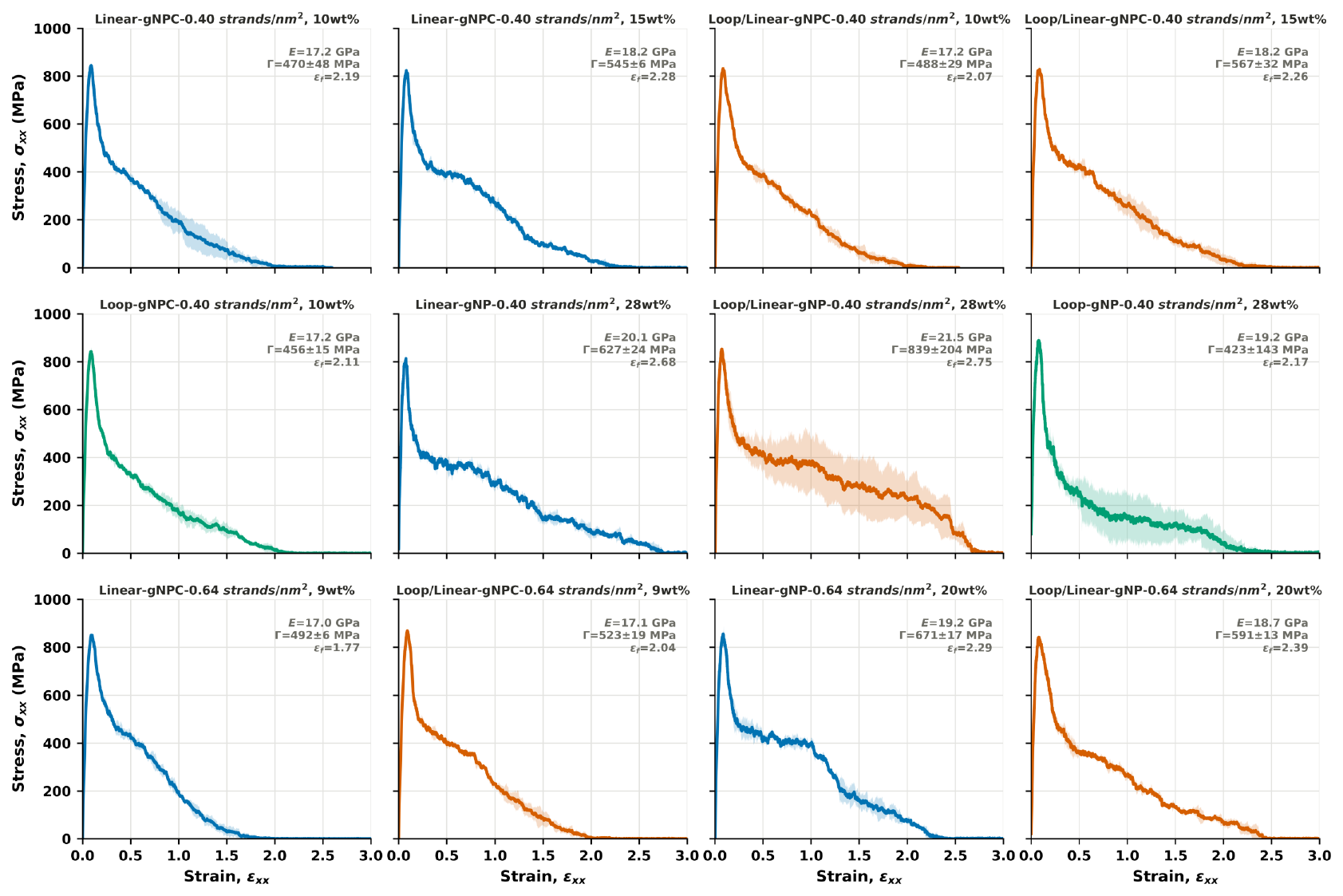}
    \caption{Averaged stress--strain curves for all twelve systems, shown with bands of one standard deviation. Each panel is annotated with average modulus \(E\), toughness \(\Gamma\) and failure strain \(\varepsilon_f\).}
    \label{SI9}
\end{figure}

\newpage
\begin{figure}[H]
    \centering
    \includegraphics[width=450pt]{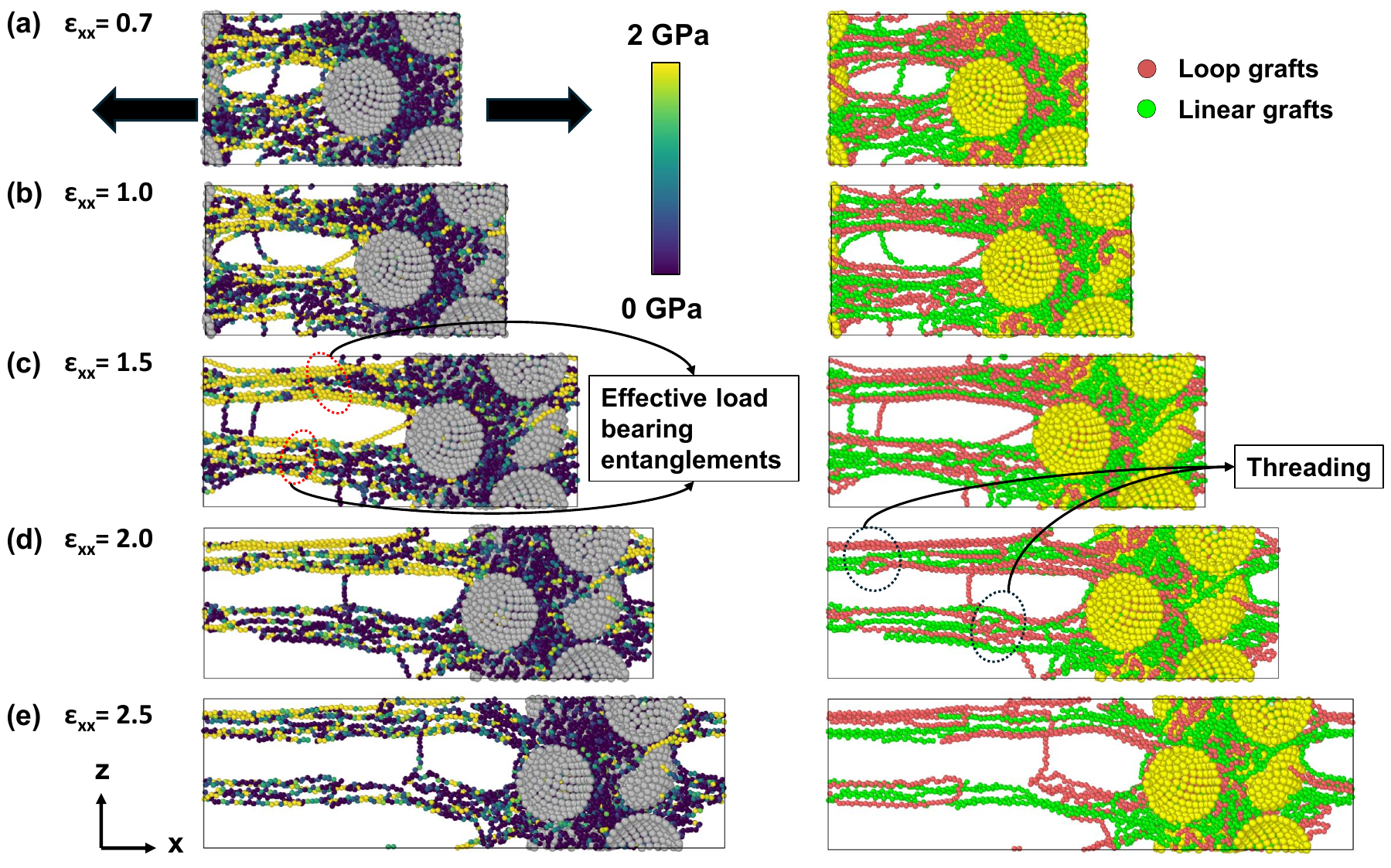}
    \caption{Stress contour maps (left) and chain–resolved representations (right) of the Loop/Linear-gNP (\(\lambda_{\text{loop}} = 0.33\) at 0.4 strands/nm$^{2}$) during tensile deformation. In the stress contour plots, grafted chains are color–mapped by their local axial stress ($\sigma_{xx}$) ranging from 0 to 2 GPa (calculated from the per-atom virial stress tensor component $\sigma_{xx}$ as output by OVITO). This dual representation highlights the spatial distribution of stress along grafted chains and the distinct deformation pathways during progressive failure. }
    \label{SI10}
\end{figure}

\clearpage

\newpage
\begin{figure}[H]
    \centering
    \includegraphics[width=450pt]{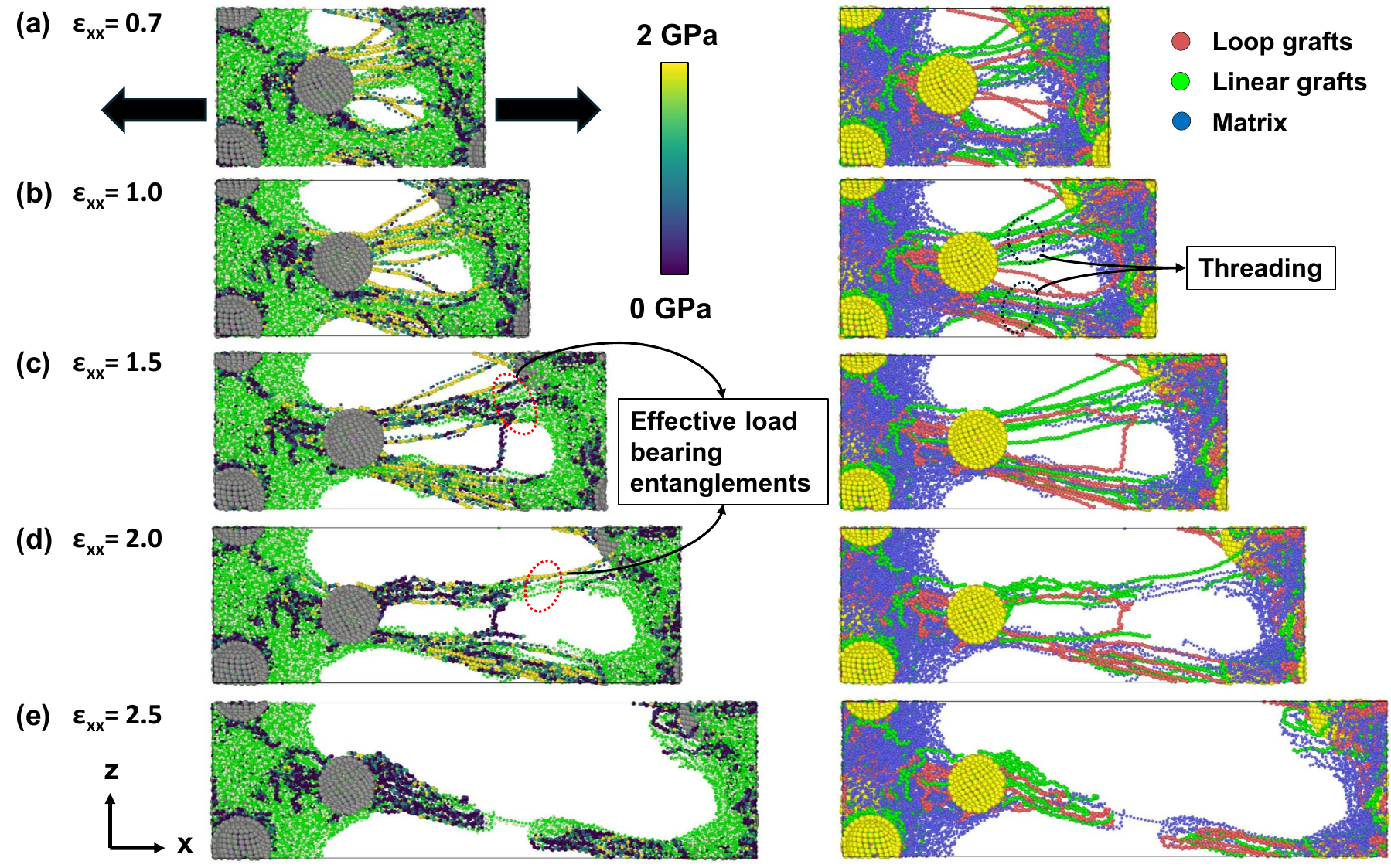}
    \caption{Stress contour maps (left) and chain–resolved representations (right) of the Loop/Linear-gNPC (\(\lambda_{\text{loop}} = 0.33\) at 0.4 strands/nm$^{2}$) during tensile deformation. In the stress contour plots, grafted chains are color–mapped by their local axial stress ($\sigma_{xx}$) ranging from 0 to 2 GPa (calculated from the per-atom virial stress tensor component $\sigma_{xx}$ as output by OVITO), while the free matrix chains are uniformly shown in green. This dual representation highlights the spatial distribution of stress along grafted chains and the matrix during progressive failure. }
    \label{SI11}
\end{figure}

\clearpage

\newpage
\begin{figure}[H]
    \centering
    \includegraphics[width=450pt]{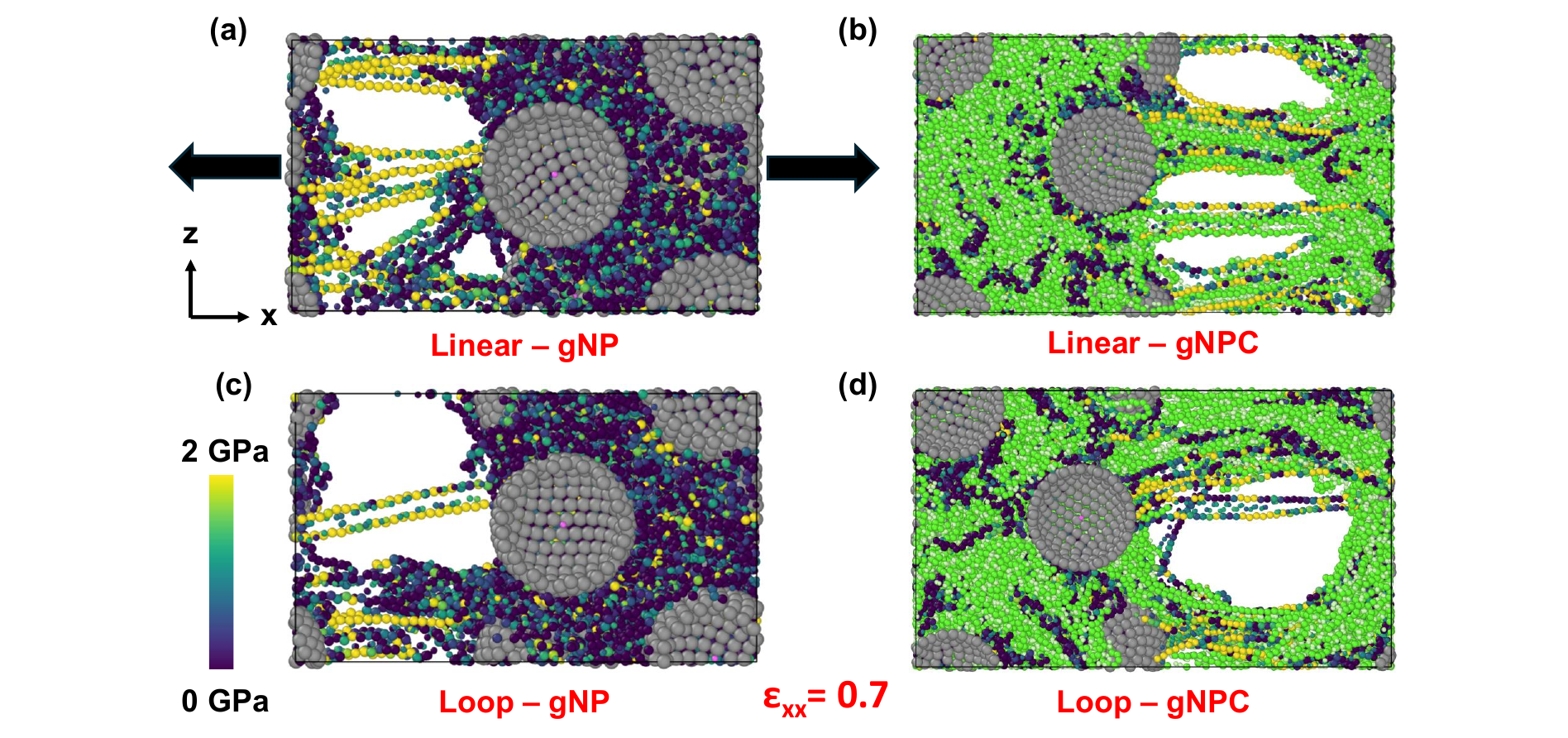}
    \caption{Stress contour maps of (a) Linear–gNP, (b) Linear–gNPC (\(\lambda_{\text{loop}} = 0\)), (c) Loop–gNP, and (d) Loop–gNPC (\(\lambda_{\text{loop}} = 1\)) systems during tensile deformation at axial strain $\varepsilon_{xx}$ of 0.7 at 0.4 strands/nm$^{2}$.}
    \label{SI12}
\end{figure}

\begin{figure}[H]
    \centering
    \includegraphics[width=450pt]{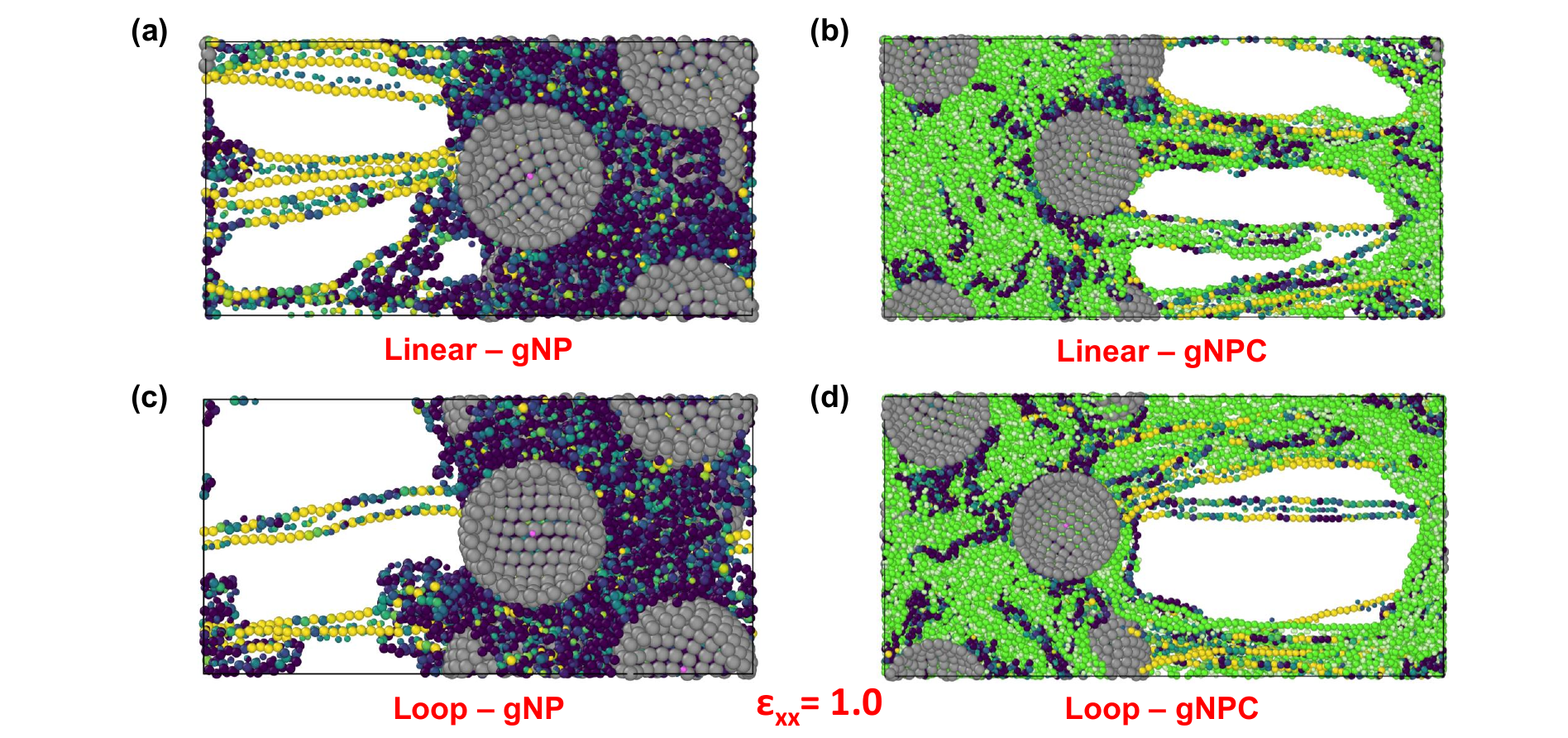}
    \caption{Stress contour maps of (a) Linear–gNP, (b) Linear–gNPC (\(\lambda_{\text{loop}} = 0\)), (c) Loop–gNP, and (d) Loop–gNPC (\(\lambda_{\text{loop}} = 1\)) systems during tensile deformation at axial strain $\varepsilon_{xx}$ of 1.0 at 0.4 strands/nm$^{2}$.}
    \label{SI13}
\end{figure}

\begin{figure}[H]
    \centering
    \includegraphics[width=450pt]{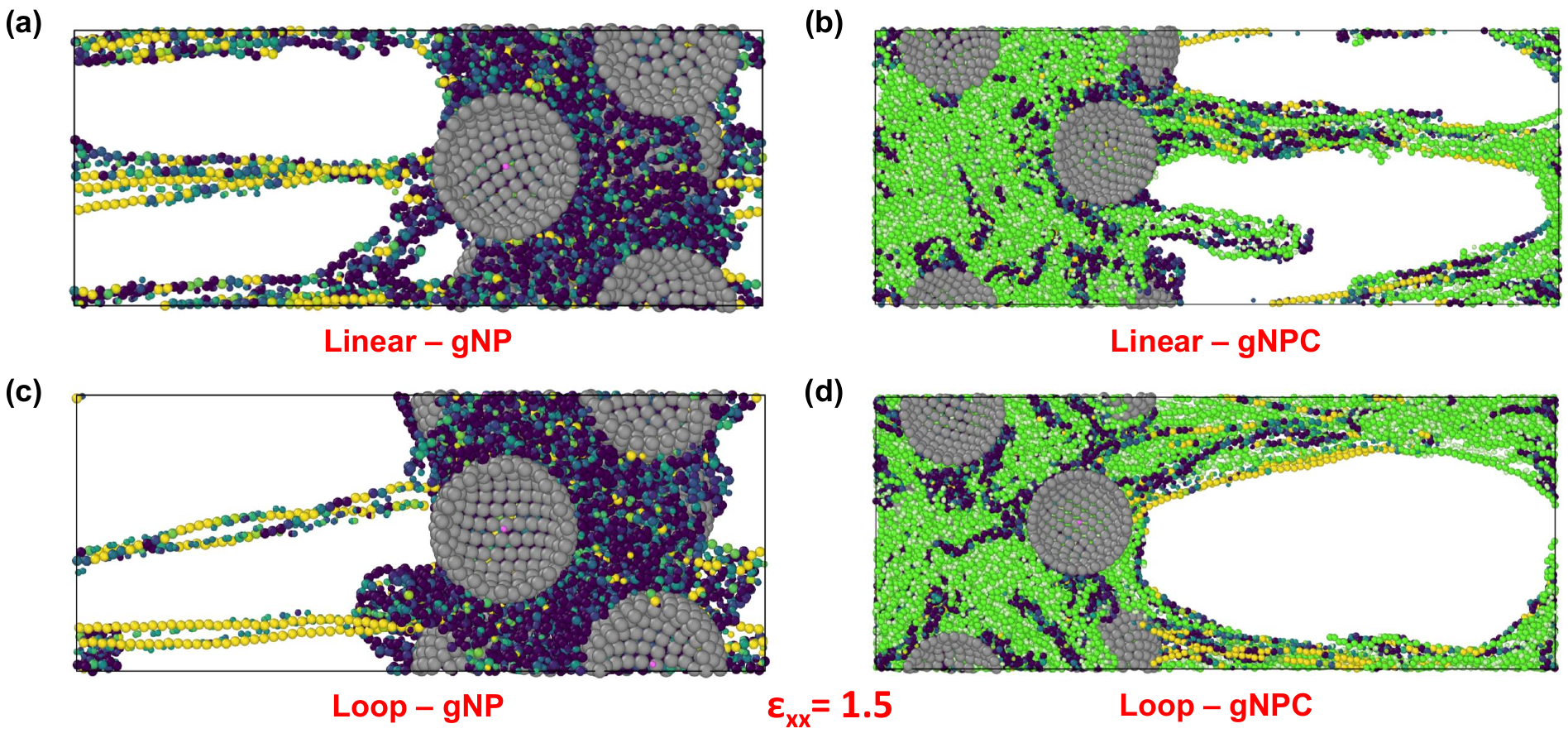}
    \caption{Stress contour maps of (a) Linear–gNP, (b) Linear–gNPC (\(\lambda_{\text{loop}} = 0\)), (c) Loop–gNP, and (d) Loop–gNPC (\(\lambda_{\text{loop}} = 1\)) systems during tensile deformation at axial strain $\varepsilon_{xx}$ of 1.5 at 0.4 strands/nm$^{2}$.}
    \label{SI14}
\end{figure}

\clearpage

\bibliography{references.bib}

\end{document}